\documentclass[review,hidelinks,nohypdvips,onetabnum,onefignum]{siamart251216}
\usepackage{amssymb,mathtools,mathrsfs}
\usepackage{array,booktabs,xcolor}
\usepackage{enumitem,needspace}
\usepackage{tikz-cd}
\counterwithout{equation}{section}
\hypersetup{hidelinks,allcolors=black}
\newcommand{\bvec}{\boldsymbol{\beta}}
\newcommand{\GG}{\mathcal G}
\newcommand{\cS}{\mathcal S}
\newcommand{\cI}{\mathcal I}
\newcommand{\Mult}{\operatorname{Mult}}
\newcommand{\Nsc}{N_{\mathrm{sc}}}
\newcommand{\Nall}{N_{\mathrm{all}}}
\newcommand{\Ngood}{N_{\mathrm{good}}}
\renewcommand{\footercopyright}{}
\hypersetup{
  pdftitle={Counting Equivalence Classes of Optimal Rank-Metric Codes with Rank-Locality from Drinfeld Modules},
  pdfsubject={Equivalence classes, rank-locality, and torsion points of Drinfeld modules}
}
\newtheorem{maintheorem}{Theorem}

\newsiamremark{remark}{Remark}
\newsiamremark{example}{Example}

\newcommand{\F}{\mathbb F}
\newcommand{\PP}{\mathbb P}
\newcommand{\C}{\mathscr C}
\newcommand{\Msg}[2]{\mathfrak M_{#1}(#2)}
\newcommand{\Amb}[2]{\mathscr V_{#1}(#2)}
\newcommand{\Mat}{\operatorname{Mat}}
\newcommand{\rank}{\operatorname{rk}}
\newcommand{\Span}{\operatorname{span}}
\newcommand{\Frac}{\operatorname{Frac}}
\newcommand{\lcm}{\operatorname{lcm}}
\newcommand{\GL}{\operatorname{GL}}
\newcommand{\degq}{\deg_\tau}
\newcommand{\pinf}{\mathfrak p_{\infty}}
\title{Counting Equivalence Classes of Optimal Rank-Metric Codes with Rank-Locality from Drinfeld Modules}
\author{Haojie Chen\thanks{Sun Yat-sen University, Guangzhou 510275, China (\email{chenhj69@mail2.sysu.edu.cn}).}
\and Chuangqiang Hu\thanks{Sun Yat-sen University, Guangzhou 510275, China (\email{huchq5@mail.sysu.edu.cn}).}
\and Guorui Ma\thanks{Corresponding author. Shanghai Institute for Mathematics and Interdisciplinary Sciences and Research Institute of Intelligent Complex Systems, Fudan University, Shanghai 200433, China \mbox{(\email{mgr18@tsinghua.org.cn})}.}}
\headers{Counting Equivalence Classes of Rank-Metric Codes}{H. Chen, C. Hu, and G. Ma}
\begin{document}
\nolinenumbers
\raggedbottom
\emergencystretch=1.5em
\maketitle

\begin{abstract}
We count equivalence classes of optimal rank-metric codes with
rank-locality obtained by evaluating linearized polynomials at torsion
points of Drinfeld modules. Fix the coefficient ring, characteristic,
rank $R$, and $\ell\geqslant2$ distinct degree-one primes defining the
repair groups. For locality $(r,R-r+1)$ and dimension
$1\leqslant k<\ell r$, a ray class determines an integer $c_*$ such
that the prescribed torsion can be rational over $\F_{q^M}$ only if
$c_*\mid M$. Every sufficiently large multiple of $c_*$ occurs.
Along these multiples the number of equivalence classes is
$\Theta(q^{M(R-1)}/M)$. The proportion of classes that have scalar
right idealizer and contain no representative from a specified family
of projective interpolation codes tends to one. The exceptional
proportion is $O(Mq^{-M})$ for $R=2$ and $O(q^{-M})$ for $R\geqslant3$.
We characterize equivalence in terms of the span of the evaluation
points and the space of linearized polynomials. We recover the
evaluation points up to a common scalar and prove that the resulting
morphism on the moduli scheme has uniformly bounded fibers on a dense
open subset. Counting Frobenius orbits on a closed subset of smaller
dimension gives the estimates for the exceptional classes.
We also determine the right idealizer after replacing the Frobenius
operator by a power and obtain arbitrarily many inequivalent codes
with common parameters and right idealizers of distinct orders.
\end{abstract}



\section{Introduction}\label{sec:intro}

Let $q$ be a prime power, and let $\F_q$ be the field of $q$ elements. The rank distance between two
matrices over $\F_q$ is the rank of their difference
\cite{Delsarte1978,Gabidulin1985}. For a matrix code $\C$ and a set $\Gamma$ of column indices,
write $\C|_\Gamma$ for the image of $\C$ under projection onto
those columns. The code $\C$ has rank-locality $(r,\delta)$ if
each column index belongs to some $\Gamma$ with
$|\Gamma|\leqslant r+\delta-1$ for which the minimum rank distance
of $\C|_\Gamma$ is at least $\delta$. We call $\Gamma$ a
\emph{repair group} and $\C|_\Gamma$ the corresponding \emph{local code}. Kadhe, El Rouayheb, Duursma, and
Sprintson bounded the minimum rank distance of a code with prescribed
locality and constructed codes attaining their bound by evaluation
on subspaces over a subfield \cite[Theorems~1--2]{Kadhe2019}.
We call a code attaining this bound \emph{optimal}.

Fix the matrix size, dimension, minimum rank distance, and locality
parameters. How many inequivalent optimal codes have these parameters?
We study this question for a family obtained from Drinfeld modules.
The right idealizer gives a first way to distinguish codes.
For every positive integer $t$ we construct $t+1$ codes with
common parameters whose right idealizers have different orders.
How many classes remain if we require the right idealizer to consist
only of scalar matrices? We answer this question by studying how
the evaluation points vary on a moduli scheme. For fixed rank and
locality parameters, Theorem~\ref{thm:classes} gives upper and lower
bounds of the same order for the total number of classes as the
extension degree grows. It also shows that the proportion of classes
with scalar right idealizer tends to one.

\Needspace{3\baselineskip}
Bastioni, Darwish, and Micheli \cite[Theorem~3.1]{BDM2026} use
Drinfeld $\F_q[T]$-modules. Each repair group comes from the torsion
at a different nonzero point of the affine line. The characteristic prime must be distinct from the primes used for
evaluation, and all the corresponding torsion points must be rational
over the field of the code. To include the point at infinity,
we work over the ring of functions regular outside a point of degree
greater than one.

Armana et al.~\cite[Definition~6.15 and Theorem~6.16]{ABCLNP2026}
also evaluate at torsion points associated with points of the
affine line. Under their hypothesis~(H), the resulting codes have
dimension $(s+1)r$ over the extension field in our notation.
Garnier et al.~\cite{GLNZ2026} develop a notion of locality independent
of a choice of matrix coordinates. Here locality always refers to
the specified columns, whereas equivalence allows arbitrary invertible
column transformations. Chen~\cite{ChenParity2026} studies a related
extremal problem in which the local parity checks are defined over a
prescribed subfield and the number of global checks is fixed.

Giannoni, Micheli, and Papikian \cite[Sections~3--4]{GMP2026} restrict
morphisms between Drinfeld modules to torsion spaces to obtain additive
rank-metric and sum-rank codes. Micheli and Papikian \cite{MP2026}
use endomorphisms of a single module to construct semifield codes.
We divide certain twisted polynomials on the right by the
isogeny associated with an ideal. On each of the chosen torsion
spaces, the resulting quotients are scalar multiples of the inverse
of the map induced by this isogeny. This determines the local codes.

We developed the construction by right division and proved the
optimality of the resulting codes independently of Xiaofeng Chen's work on
linearized interpolation~\cite{ChenInterpolation2026}.
For $\ell\leqslant q+1$, Chen's Theorem~4.2 already gives optimal
codes of every admissible dimension over every $\F_{q^M}$ with
$M\geqslant\ell R$. There is also a precise relation at fixed
evaluation points. In Proposition~\ref{prop:torsion-interpolation}
we show that the torsion spaces satisfy the rank condition in
Chen's Theorem~3.1 and that both descriptions give the same space
of linearized polynomials on these points.

This relation raises a question about the choice of evaluation points.
What proportion of the classes obtained by varying the Drinfeld module
have a representative arising from the explicit subspaces in Chen's
Theorem~4.2? Theorem~\ref{thm:classes}(ii) shows that this proportion
tends to zero, even if we allow all the subfields specified in
Proposition~\ref{prop:projective-idealizer}. The proof distinguishes
the spans of the evaluation points by properties preserved under
matrix equivalence. The exclusion concerns these explicit subspaces.
The description by general linearized interpolation in Chen's
Theorem~3.1 applies to the entire family considered here.

\subsection{The coefficient ring and the polynomials to be evaluated}\label{subsec:intro-construction}
Let $T$ be the affine coordinate on $\PP^1_{\F_q}$. Fix a monic
irreducible $\rho\in\F_q[T]$ of degree $N\geqslant2$. If $P_\rho$
is the closed point defined by $\rho$, let
\begin{equation}\label{eq:ring}
 A=\{f\in\F_q(T): f\text{ is regular outside }P_\rho\}.
\end{equation}
Hu, Huang, and Yau \cite{HHY2026} studied rank-one Drinfeld modules
over this ring. For a monic irreducible $g\ne\rho$, denote by
$\mathfrak p_g$ the prime ideal of $A$ at the point defined by $g$.
The degree-one primes are $\mathfrak p_{T-\alpha}$ for $\alpha\in\F_q$
and $\pinf$ at the pole $\infty$ of $T$.
For a nonzero ideal $J$ of $A$ set $\deg J=\dim_{\F_q}(A/J)$. The degree
of a nonzero principal ideal is divisible by $N$, so none of the
degree-one primes is principal.

Let $L$ be a field containing $\F_q$. In the twisted polynomial ring
$L\{\tau\}$ one has $\tau c=c^q\tau$ for $c\in L$. We evaluate
$P=\sum_j c_j\tau^j$ by $P(x)=\sum_j c_j x^{q^j}$, so multiplication
corresponds to composition. Write $\degq P$ for the degree in $\tau$,
with $\degq 0=-\infty$. A rank-$R$ Drinfeld $A$-module over $L$ is an
$\F_q$-algebra homomorphism $\phi:A\to L\{\tau\}$ such that
$\degq\phi_f=R\deg(fA)$ for $0\ne f\in A$, where $\phi_f=\phi(f)$.
Assume $R\geqslant2$ and suppose the kernel $\mathfrak c$ of the map
sending $f$ to the constant coefficient of $\phi_f$ is a prime of
degree greater than one. We call $\mathfrak c$ the $A$-characteristic
of $\phi$.

Choose distinct degree-one primes $\mathfrak p_1,\ldots,\mathfrak p_\ell$
of $A$. We shall use the torsion at these primes for evaluation. Fix integers
\begin{gather}
 1\leqslant\ell\leqslant q+1,\qquad 1\leqslant r<R,\qquad
 \delta=R-r+1,\qquad 1\leqslant k\leqslant\ell r,\label{eq:params}\\
 k=sr+b,\qquad 0\leqslant s<\ell,\qquad 1\leqslant b\leqslant r.
 \label{eq:kdecomp}
\end{gather}
Thus $s=\lfloor(k-1)/r\rfloor$, including when $r$ divides $k$.
Choose an integer $\nu\geqslant1$ and a monic irreducible
$\varpi\ne\rho$ of degree $N\nu-s>0$ such that the ideal $I=\mathfrak p_\varpi$ is coprime to
$\mathfrak c\prod_{h=1}^{\ell}\mathfrak p_h$. Such a choice is
possible for all sufficiently large $\nu$.

For a nonzero ideal $J$ prime to $\mathfrak c$, the $J$-torsion
$\phi[J]$ is the common kernel in an algebraic closure of $L$ of
the $\phi_f$ for $f\in J$. Let $P_I$ be the monic generator of the
left ideal generated by $\{\phi_f:f\in I\}$ in $L\{\tau\}$.
The isogeny $P_I$ associated with $I$ has kernel $\phi[I]$. Its target $\phi^I$
satisfies $P_I\phi_f=\phi_f^I P_I$ for all $f\in A$.
Define $f_i\in I$ and $Q_i\in L\{\tau\}$ by
\begin{equation}\label{eq:fi}
 f_i=\frac{\varpi(T)T^i}{\rho(T)^\nu},\qquad
 \phi_{f_i}=Q_iP_I\qquad(0\leqslant i\leqslant s).
\end{equation}
Indeed, the numerator of $f_i$ is divisible by $\varpi$ and has
degree at most $N\nu$, so $f_i$ is regular at $\infty$.
Every nonconstant $f\in A$ has $\degq\phi_f\geqslant RN$.
Division on the right by $P_I$ reduces the degree of each
$\phi_{f_i}$ from $RN\nu$ to $Rs$, even when $0<s<N$.

\begin{definition}\label{def:message}
For each extension $K/L$, define two $K$-vector subspaces of
$K\{\tau\}$ by
\begin{align}
 \Amb{K}{\phi}&=\Span_K\{\tau^j Q_i:0\leqslant i\leqslant s,\ 0\leqslant j<r\},
 \label{eq:operator-space}\\
 \Msg{K}{\phi}&=\{P\in\Amb{K}{\phi}:\degq P\leqslant Rs+b-1\}.
 \label{eq:message-space}
\end{align}
\end{definition}

For every extension $K'/K$, left scalar multiplication induces
a natural isomorphism of $K'$-vector spaces
\begin{equation}\label{eq:message-base-change}
 K'\otimes_K\Msg{K}{\phi}\ \xrightarrow{\ \sim\ }\ \Msg{K'}{\phi},
 \qquad c\otimes P\longmapsto cP .
\end{equation}
Indeed, the generators in \eqref{eq:operator-space} have coefficients
in $L$, and extending scalars preserves the kernel of the map that
takes $P$ to its coefficients of $\tau^{Rs+b},\ldots,\tau^{Rs+r-1}$.
For $b=r$ the list is empty. For fixed $I,s,r,b$, the equations
defining $\Msg{K}{\phi}$ are independent of the primes $\mathfrak p_h$.
These primes determine where the polynomials are evaluated.
The definition and \eqref{eq:message-base-change} require no
rationality assumption on the torsion points.

For $1\leqslant h\leqslant\ell$ put $W_h=\phi^I[\mathfrak p_h]$.
View the torsion points in an algebraic closure of $K$. Assume that $W_h\subseteq K$ for every $h$. Choose an ordered $\F_q$-basis
$(\beta_1^{(h)},\ldots,\beta_R^{(h)})$ of each $W_h$. Let $\Gamma_h$ be the set of $R$ coordinates indexed by this basis. Define
\begin{equation}\label{eq:theoremcode}
 \C=\bigl\{(P(\beta_v^{(h)}))_{h,v}:P\in\Msg{K}{\phi}\bigr\}
 \subseteq K^{\ell R}.
\end{equation}
Here and below, the group index $h$ precedes the basis index $v$.

The rank weight of a vector over $K$ is the dimension over $\F_q$
of the span of its entries. The minimum rank distance $d_R(\C)$
is the least rank weight of a nonzero codeword. When $K=\F_{q^M}$,
expanding each entry in a fixed $\F_q$-basis of $K$ gives one column
of a matrix. We list the matrix size, $\F_q$-dimension, minimum rank
distance, and rank-locality in that order.
Proposition~\ref{prop:torsion-interpolation} gives the following
parameters for the corresponding optimal matrix code, with $n=\ell R$.
\begin{equation}\label{eq:mainparams}
 (M\times\ell R,\ Mk,\ (\ell-s)R-b+1,\ r,\delta).
\end{equation}
For a fixed module the field needed for evaluation is determined
by Frobenius on the torsion spaces
(Proposition~\ref{prop:splitting}). Varying the auxiliary ideal $I$
while keeping $\phi$, the primes $\mathfrak p_h$, and $s,r,b$ fixed
does not change the equivalence class
(Corollary~\ref{cor:auxiliaryideal}). We therefore vary $\phi$.

\subsection{\texorpdfstring{Code equivalence and the substitution $\tau\mapsto\tau^a$}{Code equivalence after replacing tau by its a-th power}}
Write $\Mat_n(\F_q)$ for the $n\times n$ matrices over $\F_q$,
$I_n$ for the identity, and $\GL_n(\F_q)$ for the invertible matrices.
Two $M\times n$ matrix codes are equivalent if one is obtained from
the other by left and right multiplication by fixed matrices in
$\GL_M(\F_q)$ and $\GL_n(\F_q)$, respectively. Right multiplication by an element of $\GL_n(\F_q)$ can
alter the repair groups \cite[Section~4.3]{GLNZ2026}.
The right idealizer $\mathcal R(\C)$ consists of the matrices
$B\in\Mat_n(\F_q)$ for which $\C B\subseteq\C$.
Writing the codewords as matrices over $\F_q$ preserves the
right idealizer. Every right idealizer contains $\F_q I_n$.
Equivalent matrix codes have conjugate right idealizers, so codes
whose right idealizers have different orders are inequivalent.

When $k<\ell r$, Proposition~\ref{prop:matrix-recovery} gives a
criterion for equivalence even when the right idealizers agree.
It suffices to compare two spaces for each code, the $\F_q$-span
of the evaluation points and the $K$-space of polynomials being
evaluated. Equation~\eqref{eq:equiv-criterion} specifies how the
same scalar and Frobenius power must relate both pairs of spaces.
The condition on the first pair alone gives the bound on the
number of projective points that can correspond to one
equivalence class.

Let $\C_0$ be a code given by \eqref{eq:theoremcode} from a rank-$R_0$
Drinfeld module $\phi_0$ over $L_0$. Assume that $\C_0$ is defined over
$K_0=\F_{q^{M_0}}\supseteq L_0$. Write its parameters as
$(M_0\times n_0,M_0k_0,d_0,r_0,\delta_0)$, where
$n_0=\ell R_0$ and $k_0=sr_0+b_0$ with $1\leqslant b_0\leqslant r_0$.
For positive integers $a,u$ with $a\equiv1\pmod{M_0}$ set
$E_a=\F_{q^a}$ and $K=\F_{q^{aM_0u}}$. Define
\[
 \phi^{(a)}_f=\sum_j c_{f,j}\tau^{aj}
 \quad\text{if}\quad
 \phi_{0,f}=\phi_0(f)=\sum_j c_{f,j}\tau^j \qquad(f\in A).
\]
Use the same $I,s$ and primes $\mathfrak p_h$, and put $r=ar_0$, $b=ab_0$.
Denote by $\C_{a,u}$ the code \eqref{eq:theoremcode} for $\phi^{(a)}$
over $K$.

\begin{maintheorem}\label{thm:generalgrowth}
The map $\phi^{(a)}$ defines a Drinfeld module over $L_0$ of rank
$aR_0$ with the same $A$-characteristic as $\phi_0$. For each $h$, all its $\mathfrak p_h$-torsion points
are rational over $K$. The corresponding matrix code $\C_{a,u}$
is optimal and has parameters
\begin{equation}\label{eq:generalgrowthparams}
 (aM_0u\times an_0,\ a^2M_0k_0u,\ a(d_0-1)+1,\ ar_0,\ a(\delta_0-1)+1).
\end{equation}

For every $k_0$ in the stated range there is an isomorphism of
$\F_q$-algebras
\begin{equation}\label{eq:tensor-substitution}
  \mathcal R(\C_{a,u})\simeq E_a\otimes_{\F_q}\mathcal R(\C_0).
\end{equation}
If $k_0<\ell r_0$, then $\mathcal R(\C_0)$ is a field of order $q^z$
for some $z\mid\gcd(M_0,n_0)$, and $\mathcal R(\C_{a,u})$ is a field
of order $q^{az}$. Whenever $\mathcal R(\C_0)=\F_q I_{n_0}$, $\mathcal R(\C_{a,u})$ consists exactly of the matrices
representing the maps $x\mapsto\lambda x$, $\lambda\in E_a$, on
the $E_a$-span of the evaluation points of $\C_0$ in the chosen
$\F_q$-basis.

\end{maintheorem}

The tensor product in \eqref{eq:tensor-substitution} accounts for
all endomorphisms in the right idealizer. To prove this, we recover
the line spanned by the evaluation vector for $k_0<\ell r_0$ and
use the individual local codes for $k_0=\ell r_0$.
To apply the formula with $\mathcal R(\C_0)=\F_q I_{n_0}$, we next
determine when such a code exists.

\subsection{Fields of definition and right idealizers}\label{subsec:intro-generic}
We fix $A,\mathfrak c,I$, the integers in
\eqref{eq:params}--\eqref{eq:kdecomp}, and the primes $\mathfrak p_h$, with
$\ell\geqslant2$. We now let the rank-$R$ module $\phi$ vary.
Set $\mathfrak j=\prod_{h=1}^{\ell}\mathfrak p_h$.
For the proof choose an auxiliary level $\mathfrak a$ that is a product
of two distinct primes of degree greater than one and is coprime to
$\mathfrak c I\mathfrak j$. The code does not depend on a choice of level structure at $\mathfrak a$.

Write $\kappa(\mathfrak c)=A/\mathfrak c$. For
$\mathfrak l=\mathfrak j,\mathfrak a,\mathfrak a\mathfrak j$,
let $X(\mathfrak l)$ be the geometric fiber over
$\overline{\kappa(\mathfrak c)}$ of the moduli scheme of rank-$R$
Drinfeld modules with full level $\mathfrak l$
(Section~\ref{subsec:moduli}). Such a level structure identifies
$(\mathfrak l^{-1}/A)^R$ with the $\mathfrak l$-torsion, where
$\mathfrak l^{-1}$ is the inverse fractional ideal. For
$y\in X(\mathfrak j)$ or $X(\mathfrak a\mathfrak j)$, a choice of
bases in the source gives ordered bases of $\phi[\mathfrak p_h]$.
Their images under $P_I$ are bases of $W_h$. Let $\kappa(y)$ be the
residue field of $y$. Trivialize the underlying line bundle at $y$ and
define $\C_y$ by \eqref{eq:theoremcode} over $\kappa(y)$ in these bases.
Section~\ref{subsec:specialization} proves independence of the
trivialization.

Let $\operatorname{Cl}_{\mathfrak j}(A)$ be the group of fractional
ideals prime to $\mathfrak j$ modulo principal ideals with a generator
congruent to $1$ modulo $\mathfrak j$. For the class $[\mathfrak c]$
in this ray class group, set
\begin{equation}\label{eq:uniform-descent-degree}
 d_{\mathfrak c}=\deg\mathfrak c,\qquad
 f_{\mathrm{rep}}=\operatorname{ord}_{\operatorname{Cl}_{\mathfrak j}(A)}
 ([\mathfrak c]),\qquad c_*=d_{\mathfrak c}f_{\mathrm{rep}}.
\end{equation}
In particular, $c_*$ is independent of $R$ and $\mathfrak a$.

\begin{maintheorem}\label{thm:generic}
\begin{enumerate}
\item[(i)] If $k<\ell r$, each connected component of $X(\mathfrak j)$
and of $X(\mathfrak a\mathfrak j)$ contains a nonempty Zariski open
subset on which $\mathcal R(\C_y)=\F_q I_{\ell R}$.
\item[(ii)] If a rank-$R$ module of characteristic $\mathfrak c$ over
$\F_{q^M}$ has all $W_h\subseteq\F_{q^M}$, then $c_*\mid M$.
\item[(iii)] If $k<\ell r$, there exists $M_*\geqslant\ell R$ such that for every
$M\geqslant M_*$ divisible by $c_*$, such a module exists and can be
chosen to give a code with parameters \eqref{eq:mainparams} and $\mathcal R(\C)=\F_q I_{\ell R}$.
\item[(iv)] If $k=\ell r$, every code in \eqref{eq:theoremcode} is
the direct product of its local codes. Its right idealizer contains all
$\operatorname{diag}(\lambda_1 I_R,\ldots,\lambda_\ell I_R)$ with
$\lambda_h\in\F_q$ and hence strictly contains $\F_q I_{\ell R}$.
\end{enumerate}
\end{maintheorem}

The divisibility condition concerns modules with rational torsion at
the chosen primes. For $R\nmid c_*$ and $k<\ell r$, it allows
infinitely many degrees $M$ with $R\nmid M$
(Corollary~\ref{cor:nondivisible-field}). In particular, a subfield
of order $q^R$ is unnecessary for our construction.

For every $q$, fix $A$, $\mathfrak c$, three distinct degree-one primes and an
auxiliary ideal $I$ as in Section~\ref{subsec:intro-construction}
with $s=1$. Combining Theorems~\ref{thm:generalgrowth}
and~\ref{thm:generic}, we show that for each integer $t\geqslant1$
there are integers $R,D$ with $4\mid R$ and $R\mid D$ such that
every positive multiple $M$ of $D$ admits at least $t+1$ inequivalent
optimal codes with parameters
$(M\times3R,3MR/4,7R/4+1,R/2,R/2+1)$.
The rank $R$ and modulus $D$ may depend on $t$. The modules all have
rank $R$ and the prescribed characteristic, and their codes have
right idealizers of pairwise distinct orders
(Corollary~\ref{cor:many-idealizers}).

\subsection{Counting equivalence classes}

Fix the data of Theorem~\ref{thm:generic} and suppose that $k<\ell r$.
For $K=\F_{q^M}$, let $\Nall(M)$ count equivalence classes of
the matrix codes obtained from \eqref{eq:theoremcode} as $\phi$ varies
over rank-$R$ modules over $K$ of characteristic $\mathfrak c$ with
all $W_h\subseteq K$. We allow all $\F_q$-embeddings of $\kappa(\mathfrak c)$
into $K$. The equivalence relation is the one in
Definition~\ref{def:rightidealizer}, even when $M=n=\ell R$.
Let $\Nsc(M)$ count the classes for which the right idealizer is
$\F_q I_n$. This condition is independent of the representative
because equivalent codes have conjugate right idealizers.

For $M>n$, let $\Ngood(M)$ be the number of classes counted by
$\Nsc(M)$ that contain no code obtained by the projective interpolation
construction of Proposition~\ref{prop:projective-idealizer} with the
same $q,M,\ell,R,r,k$. We impose the exclusion simultaneously for
every positive divisor $e$ of $\gcd(M,R)$ and for every choice of
the other data in that construction. The inequality
$\ell\leqslant q+1$ ensures that $\ell\leqslant q^e+1$ for each
such $e$. The choice $e=\gcd(M,R)$ gives the construction in
\cite[Theorem~4.2]{ChenInterpolation2026}.

\begin{maintheorem}\label{thm:classes}
Suppose $\ell\geqslant2$ and $k<\ell r$.
\begin{enumerate}
\item[(i)] Both $\Nsc(M)$ and $\Nall(M)$ vanish if $c_*\nmid M$.
There are constants $c_1,c_2>0$, depending only on the fixed data,
such that for every sufficiently large multiple $M$ of $c_*$,
\begin{equation}\label{eq:class-count}
 c_1\,\frac{q^{M(R-1)}}{M}
 \leqslant \Nsc(M)\leqslant \Nall(M)
 \leqslant c_2\,\frac{q^{M(R-1)}}{M}.
\end{equation}
\item[(ii)] As $M$ tends to infinity through multiples of $c_*$,
\[
 \frac{\Ngood(M)}{\Nall(M)}\longrightarrow 1.
\]
More precisely, there is a constant $C>0$, depending only on the
fixed data, such that for every sufficiently large multiple $M$ of $c_*$,
\[
 0\leqslant 1-\frac{\Ngood(M)}{\Nall(M)}
 \leqslant
 \begin{cases}
 C M q^{-M},& R=2,\\
 C q^{-M},& R\geqslant3.
 \end{cases}
\]
\end{enumerate}
\end{maintheorem}

Here $n=\ell R$ and $k=\dim_K\C$ are fixed. The exponent $R-1$
is the dimension of the moduli scheme in characteristic $\mathfrak c$.
The ordered evaluation points $\beta_1,\ldots,\beta_n$ determine
a point $[\beta_1:\cdots:\beta_n]$ in projective space.
On a nonempty open subset of each component, the resulting
morphism to $\PP^{n-1}$ has fibers of uniformly bounded cardinality.
Each equivalence class of codes accounts for at most
$M|\GL_n(\F_q)|$ such points. This gives the lower bound.
For the upper bound we count Frobenius orbits on the moduli scheme.

For part~(ii) we find an open subset dense in every geometric
component on which both requirements defining $\Ngood(M)$ hold.
Its complement has dimension at most $R-2$. For $R=2$ this
complement has only finitely many geometric points. For $R\geqslant3$
we count Frobenius orbits on the complement to obtain the additional
factor $1/M$ in the bound for the number of exceptional classes.

Section~\ref{sec:coding-preliminaries} gives the preliminaries.
Section~\ref{sec:construction} relates the construction to interpolation.
Section~\ref{subsec:recover} recovers the evaluation points up to a
common scalar and gives the equivalence criterion \eqref{eq:equiv-criterion}. Sections~\ref{sec:inequivalence}
and~\ref{sec:generic} prove Theorems~\ref{thm:generalgrowth}
and~\ref{thm:generic} and combine them to construct inequivalent codes.
Section~\ref{sec:example} gives explicit examples over fields of
characteristic two. Section~\ref{sec:count} proves
Theorem~\ref{thm:classes}. The supplementary material gives the
encoding and search algorithms and verifies the finite computations.

\section{Preliminaries on rank-metric codes and Drinfeld modules}\label{sec:coding-preliminaries}

\subsection{Rank distance and matrix representations}

We write codewords as row vectors. For a field $K$, let
$\Mat_{u\times v}(K)$ denote the space of $u\times v$ matrices
over $K$. We write $\rank B$ for the rank of a matrix $B$ over
the given field.

\begin{definition}\label{def:rankweight}
Let $K/\F_q$ be a field extension. A \emph{linear rank-metric code} over $K$ is a $K$-linear subspace of $K^n$ endowed with the rank metric over $\F_q$. The rank weight
$\operatorname{wt}_R(x)$ of $x\in K^n$ is the dimension over $\F_q$
of the span of its entries. The rank distance between $x$ and $y$
is $d_R(x,y)=\operatorname{wt}_R(x-y)$.
A \emph{rank-metric code in matrix form} is an $\F_q$-linear subspace of
$\Mat_{M\times n}(\F_q)$, with weight $\operatorname{wt}_R(X)=\rank X$
and distance $d_R(X,Y)=\rank(X-Y)$. In either case the minimum
rank distance $d_R(\C)$ of a nonzero code $\C$ is the least weight
of a nonzero codeword. We put $d_R(0)=+\infty$.
\end{definition}

For $K=\F_{q^M}$ choose an ordered $\F_q$-basis of $K$. Represent $x\in K^n$ by the matrix in $\Mat_{M\times n}(\F_q)$
whose $j$-th column is the coordinate vector of $x_j$ in this basis. The dimension of the column
space is $\operatorname{wt}_R(x)$. This $\F_q$-linear map preserves rank distance
and takes a $k$-dimensional $K$-linear code to an $Mk$-dimensional
$\F_q$-linear code.

Over any extension $K/\F_q$, a $K$-linear code $\C\subseteq K^n$ of dimension $k>0$
satisfies the Singleton bound $d_R(\C)\leqslant n-k+1$
\cite{Delsarte1978,Gabidulin1985}.
Indeed, projection onto any $k-1$ coordinates has a nonzero kernel,
and a nonzero codeword in this kernel has weight at most $n-k+1$.
When $n\leqslant [K:\F_q]$, equality characterizes
\emph{maximum rank distance} (MRD) codes.

\subsection{Gabidulin codes}

\begin{definition}[{Gabidulin codes \cite{Gabidulin1985}}]
\label{def:gabidulin}
Let $\gamma_1,\ldots,\gamma_R\in K$ be linearly independent over
$\F_q$ and let $1\leqslant r\leqslant R$. The \emph{Gabidulin code}
of dimension $r$ on these points consists of all vectors
$(P(\gamma_1),\ldots,P(\gamma_R))$ with
$P(X)=\sum_{j=0}^{r-1}c_jX^{q^j}$ and $c_j\in K$.
\end{definition}

Each such $P$ is $\F_q$-linear. If $P\ne0$, it has at most $q^{r-1}$
roots, so its kernel on the span of the $\gamma_i$ has dimension at
most $r-1$. The weight of the evaluation vector is the dimension
of the image of this span. Hence evaluation is injective, the code
has dimension $r$, and its minimum rank distance is $R-r+1$ by
the Singleton bound.

\Needspace{5\baselineskip}
\subsection{Rank-locality}

\begin{definition}[{\cite[Definition~2]{Kadhe2019}}]\label{def:ranklocality}
For $\Gamma\subseteq\{1,\ldots,n\}$, let $\C|_\Gamma$ denote the image of $\C\subseteq K^n$ under projection onto the coordinates indexed by $\Gamma$.
Let $r\geqslant1$ and $\delta\geqslant2$ be integers. A
\emph{repair group} for $i$ is a set $\Gamma$ containing $i$ with
$|\Gamma|\leqslant r+\delta-1$ and $d_R(\C|_\Gamma)\geqslant\delta$.
We call $\C|_\Gamma$ the \emph{local code} on $\Gamma$. The code $\C$
has \emph{rank-locality $(r,\delta)$} if every coordinate has a
repair group.
\end{definition}

For a matrix code we use the same definition with projection onto
columns. Passing to the matrix representation commutes with
coordinate projections. Thus $\C$ and the corresponding matrix code
have the same repair groups. We list the parameters of the matrix
code in the order $(M\times n,Mk,d_R(\C),r,\delta)$
as in \cite{BDM2026}.

\begin{lemma}[{Singleton-type bound \cite[Theorem~1]{Kadhe2019}}]
\label{thm:localitysingleton}
Let $K=\F_{q^M}$ with $M\geqslant n$. If $\C\subseteq K^n$ has
dimension $k>0$ and rank-locality $(r,\delta)$, then
\begin{equation}\label{eq:localitysingleton}
 d_R(\C)\leqslant n-k+1-
 \left(\left\lceil\frac{k}{r}\right\rceil-1\right)(\delta-1).
\end{equation}
\end{lemma}

We call a code with rank-locality $(r,\delta)$ \emph{optimal} if it
attains \eqref{eq:localitysingleton}. For the rest of this subsection,
suppose the coordinates are partitioned into $\ell$ repair groups of
size $R=r+\delta-1$. Each local code has dimension at most $r$
by the Singleton bound. Thus $k\leqslant\ell r$. Writing
$k=sr+b$ as in \eqref{eq:kdecomp}, we obtain
\begin{equation}\label{eq:bound}
 d_R(\C)\leqslant n-sR-b+1=(\ell-s)R-b+1.
\end{equation}

In this setting \eqref{eq:bound} holds over every extension $K/\F_q$,
including the fields used in Section~\ref{sec:generic}. Indeed,
projection onto any $s$ groups and $b-1$ further coordinates has
image of dimension at most $sr+b-1=k-1$. A nonzero codeword in the
kernel has weight at most $n-sR-b+1$.

\begin{lemma}\label{lem:optimallocal}
Let the coordinates of $\C$ be partitioned into $\ell$
repair groups of size $R=r+\delta-1$, and write $k=sr+b$ as in
\eqref{eq:kdecomp}. If $s\geqslant1$ and equality holds in
\eqref{eq:bound}, every local code has dimension $r$ and minimum
rank distance $\delta$.
\end{lemma}

\begin{proof}
If one local code had dimension at most $r-1$, we could include
its group among the $s$ groups used to derive \eqref{eq:bound} and project onto $b$ further
coordinates. These groups and coordinates exist because $s<\ell$ and $b\leqslant r$.
The image would still have dimension at most
$(r-1)+(s-1)r+b=k-1$. A nonzero codeword in the kernel would have
weight at most $n-sR-b$, contrary to equality in \eqref{eq:bound}.
Thus each local code has dimension $r$, and
the Singleton bound gives a minimum rank distance of at most
$R-r+1=\delta$. The reverse inequality is part of
Definition~\ref{def:ranklocality}.
\end{proof}

\subsection{Matrix equivalence and right idealizers}

\begin{definition}\label{def:rightidealizer}
Matrix codes $\C,\C'\subseteq\Mat_{M\times n}(\F_q)$ are
\emph{equivalent} if $\C'=U\C V$ for some $U\in\GL_M(\F_q)$ and
$V\in\GL_n(\F_q)$. For a matrix code with $n$ columns or a linear code in $K^n$, the \emph{right idealizer} $\mathcal R(\C)$
is the $\F_q$-algebra of matrices $B\in\Mat_n(\F_q)$ such that
$\C B\subseteq\C$ \cite[Definition~3.1]{LiebholdNebe2016}.
In particular, $\F_q I_n\subseteq\mathcal R(\C)$, with equality
if and only if every matrix in $\mathcal R(\C)$ is scalar.
\end{definition}

For $K=\F_{q^M}$, multiplication on the right by $B\in\Mat_n(\F_q)$
commutes with passing from a vector in $K^n$ to its matrix over
$\F_q$. Thus $\C$ and its matrix representation have the same
right idealizer.
Definition~\ref{def:rightidealizer} gives
\begin{equation}\label{eq:idealizerconjugacy}
 \mathcal R(U\C V)=V^{-1}\mathcal R(\C)V
\end{equation}
for matrix codes \cite[Section~3]{LiebholdNebe2016},
\cite[Section~4]{LTZ2017}. For a linear code in $K^n$ over any $K\supseteq\F_q$,
the same calculation gives $\mathcal R(\C V)=V^{-1}\mathcal R(\C)V$.
Codes whose right idealizers have different orders are therefore
inequivalent. An invertible column transformation $V$ need not
preserve the given partition of the coordinates into repair groups.

Let $G\in\Mat_{k\times n}(K)$ be a generator matrix, that is, a
matrix whose rows form a $K$-basis of $\C\subseteq K^n$. We write
$\ker G$ for the space of columns $v\in K^{n\times1}$ with $Gv=0$.
Thus $\ker G\cap\F_q^{n\times1}$ consists of the columns $v$ over
$\F_q$ such that $xv=0$ for all $x\in\C$. This space is independent
of the choice of $G$. Let the columns of $H\in\Mat_{n\times(n-k)}(K)$
form a basis of $\ker G$. We use this orientation for a
\emph{parity-check matrix}, so $\C=\{x\in K^n:xH=0\}$. Testing
whether the rows of $GB$ belong to $\C$ gives
\begin{equation}\label{eq:generalidealizertest}
 \mathcal R(\C)=\{B\in\Mat_n(\F_q):GBH=0\}.
\end{equation}
These equations are $\F_q$-linear in the entries of $B$. For an
extension $K'/K$ let $\C_{K'}=\Span_{K'}(\C)$. The matrices $G,H$
keep their ranks over $K'$ and still satisfy $GH=0$, so they serve
as generator and parity-check matrices of $\C_{K'}$. For each $B$
the entries of $GBH$ lie in $K$ and vanish over $K'$ exactly when
they vanish over $K$. Hence $\mathcal R(\C_{K'})=\mathcal R(\C)$
inside $\Mat_n(\F_q)$.

\subsection{Twisted polynomials}\label{subsec:twisted-polynomials}

\begin{definition}\label{def:twisted}
For a field $K\supseteq\F_q$, the ring $K\{\tau\}$ consists of
finite sums $\sum_{i\geqslant0}c_i\tau^i$ with coefficients in $K$.
Addition is coefficientwise, and multiplication is determined by
$(a\tau^i)(b\tau^j)=ab^{q^i}\tau^{i+j}$.
Sending $P=\sum_i c_i\tau^i$ to $P(X)=\sum_i c_iX^{q^i}$
identifies $K\{\tau\}$ with the ring of $q$-linearized polynomials
under addition and composition. In particular, $1$ corresponds to
$X$, and $PQ$ acts by $x\mapsto P(Q(x))$. Evaluation gives an
$\F_q$-linear map on each extension of $K$ because $q$-power maps
are additive and fix $\F_q$. Distinct twisted polynomials can induce
the same map on a finite field. The $\tau$-degree of $P\ne0$ is
$\degq P=\max\{i:c_i\ne0\}$. We set
$\degq0=-\infty$.
\end{definition}

\begin{lemma}\label{lem:root-dimension}
For a nonzero $P$ with $\degq P=d$, the ordinary degree of $P(X)$ is $q^d$, so its
root space has dimension at most $d$ over $\F_q$
\cite[Section~3.1]{Papikian2023}. Also, $P(X)$ is separable exactly
when $c_0\ne0$.
\end{lemma}
\begin{proof}
The roots form an $\F_q$-vector space of cardinality at most $q^d$. Separability
is equivalent to $c_0\ne0$ since $P'(X)=c_0$.
\end{proof}

\begin{proposition}\label{prop:tau-division}
Degrees add under multiplication of nonzero twisted polynomials.
In particular, cancellation holds on either side. Right division
by a monic $P$ gives, for each $D\in K\{\tau\}$, a unique expression
$D=QP+S$ with $\degq S<\degq P$. Every nonzero left ideal is
generated by its monic element of least degree. For a
left ideal given by finitely many generators,
this element is their monic greatest common right divisor and can
be computed by the Euclidean algorithm.
\end{proposition}
\begin{proof}
The product of two nonzero twisted polynomials has degree equal
to the sum of their degrees. Subtracting a suitable left multiple
of $P$ cancels the leading term of the dividend. Iterating gives
division with remainder, and additivity of the degree gives uniqueness.
Dividing each element of a nonzero left ideal by its monic element
of least degree gives remainder zero by minimality. This proves
the assertion about generators and justifies the Euclidean algorithm.
\end{proof}

For $j\geqslant0$, the superscript $[j]$ denotes the $q^j$-power
map applied to coefficients of twisted polynomials or entries of
vectors and matrices. In particular $\tau^jP=P^{[j]}\tau^j$. Over a
perfect field we allow $j<0$ by using inverse Frobenius and write
$\mathscr B^{[j]}=\{x^{[j]}:x\in\mathscr B\}$ for the corresponding
conjugate of a linear code $\mathscr B$.

\subsection{The coefficient ring and the isogenies associated with ideals}

Recall that $P_\rho$ is the point of $\PP^1_{\F_q}$ defined by the
monic irreducible polynomial $\rho$ of degree $N\geqslant2$.
Regularity away from $P_\rho$, in particular at $\infty$, gives
\begin{equation}\label{eq:Aexplicit}
 A=\{g(T)/\rho(T)^\nu:g\in\F_q[T],\
       \nu\in\mathbb Z_{\geqslant0},\ \deg g\leqslant N\nu\}.
\end{equation}
The elements $T_i=T^i/\rho$, $0\leqslant i<N$, generate $A$
over $\F_q$. Indeed, $T^N/\rho$ is a linear combination of $1$ and
the $T_i$ because $\rho$ is monic. For $0\leqslant j\leqslant N\nu$,
$T^j/\rho^\nu$ is a product of $\nu$ factors of the form
$T^i/\rho$ with $0\leqslant i\leqslant N$.
It is useful to record these generators as a presentation.
Map an indeterminate $Z_i$ to $T_i$ for $0\leqslant i<N$. This gives a
surjection $\F_q[Z_0,\ldots,Z_{N-1}]\to A$ with kernel
\begin{equation}\label{eq:ringpresentation}
 J_\rho=(Z_i\rho(T)-T^i:0\leqslant i<N)
 \cap\F_q[Z_0,\ldots,Z_{N-1}].
\end{equation}

The ring $A$ is a Dedekind domain with unit group $\F_q^\times$.
Write $\operatorname{Cl}(A)$ for its ideal class group. Degree induces
an isomorphism $\operatorname{Cl}(A)\simeq\mathbb Z/N\mathbb Z$,
since $\operatorname{Cl}(A)$ is the quotient of the divisor class
group of the projective line by the subgroup generated by the
class of $P_\rho$, which has degree $N$
\cite[Sections~2.2--2.3]{HHY2026}. For $0\ne f\in A$ put
$\deg_A(f)=-Nv_{P_\rho}(f)$, where $v_{P_\rho}$ is the normalized
valuation at $P_\rho$. The principal divisor of $f$ has degree zero,
so $\deg_A(f)=\deg(fA)=\dim_{\F_q}(A/fA)$.

Let $\varpi\ne\rho$ be monic irreducible of degree $e$.
The prime $\mathfrak p_\varpi$ at its closed point $P_\varpi$
consists of the fractions in \eqref{eq:Aexplicit} with $\varpi\mid g$.
For every $\nu\geqslant\lceil e/N\rceil$, put $s=N\nu-e$. Then
\begin{equation}\label{eq:primeideal}
 \mathfrak p_\varpi=(\varpi/\rho^\nu,T^s\varpi/\rho^\nu).
\end{equation}
Indeed, away from $P_\rho$ the divisors of zeros of the two generators
are $P_\varpi+s\infty$ and $P_\varpi+sP_T$, respectively, where
$P_T$ is the point $T=0$. Their pointwise minimum is $P_\varpi$.
Thus $\mathfrak p_\varpi$ is principal exactly when $N\mid e$.
Indeed, if $N\mid e$, take $s=0$ in \eqref{eq:primeideal}.
The converse follows from the degree of a principal ideal.
The degree-one primes are $\pinf$ and $\mathfrak p_{T-\alpha}$ for
$\alpha\in\F_q$. All are nonprincipal. For such a prime $\mathfrak p$
we write $f(\mathfrak p)$ for the image of $f$ in $A/\mathfrak p=\F_q$.

\begin{definition}[{\cite[Definition~A.2 and Corollary~A.14]{Papikian2023}}]
\label{def:drinfeldmodule}
Let $L\supseteq\F_q$ be a field and let $R$ be a positive integer.
A \emph{Drinfeld $A$-module of rank $R$} over $L$ is an
$\F_q$-algebra homomorphism $\phi:A\to L\{\tau\}$, $f\mapsto\phi_f$,
such that $\degq\phi_f=R\deg_A(f)$ for every $0\ne f\in A$.
The \emph{structure map} $\gamma:A\to L$ sends $f$ to the coefficient
of $\tau^0$ in $\phi_f$. The \emph{$A$-characteristic} is $\ker\gamma$.
\end{definition}

Fix an algebraic closure $\overline L$ of $L$. Give its additive
group the $A$-action $f\cdot x=\phi_f(x)$. For a nonzero ideal $J$
and an extension $K/L$, let $\phi[J](K)$ be the common kernel in
$K$ of the maps $\phi_f$ for $f\in J$.
The \emph{$J$-torsion} of $\phi$ is $\phi[J]=\phi[J](\overline L)$.
We say $J$ is prime to the characteristic if $J$ is not contained
in $\ker\gamma$. In this case some $f\in J$ has $\gamma(f)\ne0$,
so all $J$-torsion points are separable over $L$. Moreover, $\phi[J]\simeq(A/J)^R$ as $A$-modules and hence
$\dim_{\F_q}\phi[J]=R\deg J$.

The Chinese remainder theorem reduces these
formulas to $J=\mathfrak p^e$ for a prime $\mathfrak p$.
Choose $t\geqslant e$ with $\mathfrak p^t=(g)$, using finiteness
of $\operatorname{Cl}(A)$. The separable polynomials $\phi_g(X)$
and $\phi_{g^2}(X)$ have respectively $q^{Rt\deg\mathfrak p}$ and
$q^{2Rt\deg\mathfrak p}$ roots. Decompose $\phi[\mathfrak p^{2t}]$
over the discrete valuation ring $A_{\mathfrak p}$ into nonzero
cyclic summands of lengths $e_i\leqslant 2t$. The
$\mathfrak p^t$-torsion in the $i$-th summand has length $\min(e_i,t)$.
Each factor of length one has $q^{\deg\mathfrak p}$ elements, so
the two root counts give $\sum_i\min(e_i,t)=Rt$ and
$\sum_i e_i=2Rt$.
Since $2\min(e_i,t)\geqslant e_i$ with equality only at $2t$ for
positive $e_i$, there are $R$ summands, each of length $2t$.
Taking $\mathfrak p^e$-torsion proves both formulas.

A \emph{morphism} from $\phi$ to a Drinfeld $A$-module $\psi$ over
$L$ is a twisted polynomial $u\in L\{\tau\}$ satisfying
$u\phi_f=\psi_fu$ for all $f\in A$. A nonzero morphism is an
\emph{isogeny} \cite[Definition~A.4]{Papikian2023}.

\begin{definition}\label{def:idealisogeny}
For a nonzero ideal $I$ prime to the characteristic of $\phi$, the
isogeny $P_I$ associated with $I$ is the monic generator of the left ideal
$\sum_{f\in I}L\{\tau\}\phi_f$.
\end{definition}

Hu, Huang, and Yau use the term \emph{annihilator} for this
polynomial \cite[Definition~3.11]{HHY2026}. In
Definition~\ref{def:idealisogeny} we take the left ideal generated
by all the $\phi_f$ with $f\in I$. If $g_1,\ldots,g_t$ generate
$I$ as an ideal of $A$, then
\[
 \sum_{f\in I}L\{\tau\}\phi_f
 =\sum_{i=1}^t L\{\tau\}\phi_{g_i}.
\]
Indeed, an expression $f=\sum_i a_i g_i$ with $a_i\in A$ gives
$\phi_f=\sum_i\phi_{a_i}\phi_{g_i}$, and each $g_i$ belongs to $I$.
By Proposition~\ref{prop:tau-division}, $P_I$ is the monic greatest
common right divisor of $\phi_{g_1},\ldots,\phi_{g_t}$.
To see the divisibility directly, each $\phi_{g_i}$ belongs to
$L\{\tau\}P_I$. If $D$ divides every $\phi_{g_i}$ on the right,
then the displayed left ideal is contained in $L\{\tau\}D$, so
$D$ divides $P_I$ on the right.

Every $\phi_f$ with $f\in I$ vanishes on $\ker P_I$. Conversely,
$P_I$ is a sum of left multiples of the $\phi_{g_i}$, so it vanishes
on $\phi[I]$. Thus $\ker P_I=\phi[I]$ in $\overline L$.
Since $P_I$ divides on the right some $\phi_f$ with $\gamma(f)\ne0$,
its coefficient of $\tau^0$ is nonzero. Hence $P_I(X)$ is separable
and $\degq P_I=R\deg I$ since $\dim_{\F_q}\phi[I]=R\deg I$.

Right multiplication by $\phi_f$ preserves the left ideal for
every $f\in A$, since $I$ is an ideal. We can therefore define
$\phi_f^I\in L\{\tau\}$ by
\begin{equation}\label{eq:idealaction}
 P_I\phi_f=\phi_f^I P_I\qquad(f\in A).
\end{equation}
Right cancellation shows that $f\mapsto\phi_f^I$ is an
$\F_q$-algebra homomorphism. Comparison of degrees and of the
coefficients of $\tau^0$ gives the same rank and structure map as
for $\phi$. This defines the target $\phi^I$ of the isogeny $P_I$.

For $f\in I$, right division of $\phi_f$ by $P_I$ gives a quotient
$Q(f)\in L\{\tau\}$ with
\begin{equation}\label{eq:quotient}
 \phi_f=Q(f)P_I,\qquad
 \degq Q(f)=R\bigl(\deg_A(f)-\deg I\bigr)\quad(f\ne0).
\end{equation}
In particular, $Q_i=Q(f_i)$ in \eqref{eq:fi}. For $g\in A$,
the identity $\phi_f\phi_g=\phi_g\phi_f$ and \eqref{eq:idealaction}
give $Q(f)\phi_g^I P_I=\phi_gQ(f)P_I$. Cancelling $P_I$ shows that
$Q(f)$ is a morphism from $\phi^I$ to $\phi$.

\subsection{\texorpdfstring{Moduli schemes in fixed $A$-characteristic}{Moduli schemes in fixed A-characteristic}}
\label{subsec:moduli}

Let $\mathfrak c$ be the characteristic prime in
Theorem~\ref{thm:generic}. Throughout this subsection $\mathfrak l$
is a nonzero proper ideal of $A$ prime to $\mathfrak c$.
Write $A[1/\mathfrak l]$ for the coordinate ring of the open
subscheme of $\operatorname{Spec} A$ obtained by removing the
primes dividing $\mathfrak l$. The structure map of a module of
characteristic $\mathfrak c$ extends to this ring.

The inverse fractional ideal is
$\mathfrak l^{-1}=\{x\in\F_q(T):x\mathfrak l\subseteq A\}$.
A \emph{full level-$\mathfrak l$ structure} on $\phi$ over $L$
is an $A$-linear isomorphism from $(\mathfrak l^{-1}/A)^R$ to
$\phi[\mathfrak l](L)$ \cite[Section~2.2, (2.4)]{HartlYu2025}.
The source is free of rank $R$ over $A/\mathfrak l$, as one sees
by localizing at each prime dividing $\mathfrak l$ and using the
Chinese remainder theorem. A full level structure therefore exists
over $L$ exactly when the entire $\mathfrak l$-torsion is rational
over $L$. For $\mathfrak l=\mathfrak j=\prod_h\mathfrak p_h$,
fixing an $\F_q$-basis in each factor of the source identifies
the level structure with an ordered $\F_q$-basis of
$\phi[\mathfrak p_h](L)$ for each $h$.

An isomorphism of Drinfeld modules over $L$ has $\tau$-degree zero
by additivity of degree. It is therefore multiplication by some
$u\in L^\times$. Conjugation by $u$ replaces each coefficient
$c_j$ of $\tau^j$ by $u^{1-q^j}c_j$.
An isomorphism of modules with level structure must also carry one
level structure to the other. An automorphism preserving full level
fixes a nonzero torsion point, so $u=1$.

In a family, the underlying one-dimensional space is replaced by a
line bundle. The full level structure identifies the constant group
scheme attached to $(\mathfrak l^{-1}/A)^R$ with the group scheme of
$\mathfrak l$-torsion. Write $\widehat A$ for the profinite completion
of $A$. Let $\mathcal K(\mathfrak l)$ be the kernel of reduction
modulo $\mathfrak l$ in $\GL_R(\widehat A)$. This subgroup reduces
to the identity at every prime dividing $\mathfrak l$.
In particular, it is fine in the sense of
\cite[Definition~2.6]{HartlYu2025}, which requires unipotent
reduction at some prime. The full level moduli problem is represented
by a scheme $\mathcal Y^R(\mathfrak l)$, smooth of relative dimension
$R-1$ over $\operatorname{Spec}A[1/\mathfrak l]$
\cite[Theorem~2.3 and Proposition~2.8(2)]{HartlYu2025}.
On an open set where the universal line bundle is trivialized, the
coefficients of the universal $\phi_f$ are regular functions.

Put $\kappa(\mathfrak c)=A/\mathfrak c$. The quotient map followed
by inclusion in an algebraic closure defines the geometric fiber
\begin{equation}\label{eq:geometric-level-fiber}
 X(\mathfrak l)=\mathcal Y^R(\mathfrak l)
 \times_{\operatorname{Spec} A[1/\mathfrak l]}
 \operatorname{Spec}\overline{\kappa(\mathfrak c)}.
\end{equation}
Smoothness implies that its local rings are regular, hence domains.
Its irreducible components are disjoint, so every connected component
is integral.

Recall that $\operatorname{Cl}_{\mathfrak l}(A)$ is the group of
fractional ideals prime to $\mathfrak l$ modulo principal ideals
admitting a generator congruent to $1$ modulo $\mathfrak l$.
The natural surjection onto $\operatorname{Cl}(A)$ has kernel
$(A/\mathfrak l)^\times/\F_q^\times$.

\begin{lemma}\label{lem:component-action}
The ray class group $\operatorname{Cl}_{\mathfrak l}(A)$ acts simply
transitively on the connected components of $X(\mathfrak l)$.
In particular, there are $N\lvert(A/\mathfrak l)^\times\rvert/(q-1)$
components. Arithmetic Frobenius over $\kappa(\mathfrak c)$ acts by
translation by $[\mathfrak c]$ or its inverse, according to the
reciprocity convention. Each orbit therefore has length equal to
the order of $[\mathfrak c]$ in $\operatorname{Cl}_{\mathfrak l}(A)$.
\end{lemma}

\begin{proof}
The description of connected components in terms of Drinfeld modules of rank one in
\cite[Section~1, after Definition~1.1]{BockleBreuer2021} gives
$\lvert\operatorname{Cl}_{\mathfrak l}(A)\rvert$ components.
The kernel above and $\lvert\operatorname{Cl}(A)\rvert=N$ give the
stated count. The inclusion of $X(\mathfrak l)$
in the geometric special fiber of the arithmetic Satake
compactification has dense image, and the two fibers have the same
number of connected components
\cite[Theorem~1.3(2) with $h=1$, and Theorem~1.3(5)]{HartlYu2025}.
Indeed, $\det\mathcal K(\mathfrak l)$ is the kernel of reduction
of $\widehat A^\times$ modulo $\mathfrak l$. The inclusion therefore
induces a bijection between the sets of connected components.
This bijection commutes with Frobenius and with the action of
$\GL_R(A/\mathfrak l)$ on the level structures.

To track the action, let $S$ be the spectrum of the strict
henselization of $A_{\mathfrak c}$, with closed point $\bar s$
and generic point $\eta$. Write $\overline Y$ for the arithmetic
Satake compactification at level $\mathfrak l$ pulled back to $S$.
The comparison in \cite[Lemma~6.9 and the proof of
Theorem~6.6(8)]{HartlYu2025} gives canonical bijections
\[
 \pi_0(X(\mathfrak l))\longrightarrow
 \pi_0(\overline Y_{\bar s})\longrightarrow
 \pi_0(\overline Y)\longleftarrow
 \pi_0(\overline Y_\eta).
\]
The first is the bijection just proved. The second follows from
properness over the henselian base. For the last one, normality
is preserved by strict henselization, which is ind-\'etale, and
flatness is preserved by base change. The connected components of
the normal total space are integral, and flatness makes each of
them dominate $S$. Restriction to $\eta$ therefore gives an integral
nonempty generic fiber on each component.

Over a geometric generic point the open moduli space is dense in
its normal compactification. The determinant given by the Weil
pairing identifies its geometric components with the points of the
moduli scheme of Drinfeld modules of rank one with full level-$\mathfrak l$ structure
\cite[Proposition~2.5 and (2.12)]{HartlYu2025}. These points form a torsor under $\operatorname{Cl}_{\mathfrak l}(A)$. The ray class
field is unramified at $\mathfrak c$, so all these points are rational over the fraction field of the strict henselization. Thus the generic
components in the display are geometrically connected. Each map in
the display commutes with the action of $\GL_R(A/\mathfrak l)$ and with the action
on the strict henselization lifting residue field Frobenius. By
reciprocity the induced action of Frobenius on the connected components is translation by
$[\mathfrak c]$ or its inverse.

An element acting by translation on a torsor has all its orbits
of length equal to its order.
\end{proof}

For the coprime levels $\mathfrak a,\mathfrak j$ of
Section~\ref{subsec:intro-generic}, let $\pi$ and $\pi_{\mathrm{rep}}$
denote the maps from $X(\mathfrak a\mathfrak j)$ to $X(\mathfrak a)$
and $X(\mathfrak j)$, respectively. Both are defined over
$\kappa(\mathfrak c)$ before geometric base change. The map $\pi$
forgets the level-$\mathfrak j$ structure, that is, the bases of the $\phi[\mathfrak p_h]$. Its geometric fibers consist
of all choices of these bases, on which
$\GL_R(A/\mathfrak j)=\prod_{h=1}^{\ell}\GL_R(\F_q)$ acts simply
transitively. Thus $\pi$ is a finite \'etale torsor under this group
\cite[Section~2.2, (2.6)--(2.8)]{HartlYu2025}. Similarly,
$\pi_{\mathrm{rep}}$ forgets the auxiliary level and is a finite
\'etale torsor under $\GL_R(A/\mathfrak a)$. In particular both maps
are surjective. The three schemes and the two maps form the
diagram
\begin{equation}\label{eq:level-diagram}
\begin{tikzcd}[column sep=large]
  & X(\mathfrak{aj}) \arrow[dl, "\pi"'] \arrow[dr, "\pi_{\mathrm{rep}}"] & \\
  X(\mathfrak a) & & X(\mathfrak j)
\end{tikzcd}.
\end{equation}

\section{Evaluation on torsion points and linearized interpolation}\label{sec:construction}

We retain the data of Section~\ref{subsec:intro-construction}.
A choice of $\phi$ determines the subspaces $W_h$. We show
that the quotients $Q_i$ give a basis adapted to interpolation
on these spaces. We then determine how changing $I$ affects the
equivalence class and which extensions contain all the evaluation
points for a fixed module.

\subsection{The restrictions of the quotients to torsion}

For $f\in I$, let $Q(f)$ be the twisted polynomial determined by
$\phi_f=Q(f)P_I$ as in \eqref{eq:quotient}. Thus $Q_i=Q(f_i)$ in
\eqref{eq:fi}. We first compute $Q(f)$ on the torsion at one prime.

\begin{lemma}\label{lem:localinverse}
Let $\mathfrak p$ be a degree-one prime coprime to $I\mathfrak c$.
Then $P_I$ induces an $\F_q$-linear isomorphism
$\phi[\mathfrak p]\to\phi^I[\mathfrak p]$. Its inverse
$S_{\mathfrak p}$ satisfies
\begin{equation}\label{eq:localquotient}
 Q(f)(x)=f(\mathfrak p)S_{\mathfrak p}(x)
 \qquad(f\in I,\ x\in\phi^I[\mathfrak p]).
\end{equation}
In particular, $S_{\mathfrak p}$ is the restriction of a twisted
polynomial over $L$.
\end{lemma}

\begin{proof}
By \eqref{eq:idealaction}, $P_I$ maps $\phi[\mathfrak p]$ into
$\phi^I[\mathfrak p]$. Choose $a\in I$ with $a\equiv1\pmod{\mathfrak p}$.
For $y\in\phi[\mathfrak p]$ the $A$-action factors through
$A/\mathfrak p=\F_q$. Hence $Q(f)(P_I(y))=\phi_f(y)=f(\mathfrak p)y$
for every $f\in I$.
Taking $f=a$ proves injectivity. Both torsion spaces have
$\F_q$-dimension $R$, so the restriction of $P_I$ is bijective with
inverse $Q(a)|_{\phi^I[\mathfrak p]}$. The formula follows for all $f$.
\end{proof}

Thus $\phi[\mathfrak p]$ and $\phi^I[\mathfrak p]$ are rational over
exactly the same extensions of $L$.

\subsection{Independence of the evaluation vectors}

The functions $f_i$ of \eqref{eq:fi} have poles of order $\nu$ at
$P_\rho$, since $\rho$ divides neither $\varpi$ nor $T$.
In particular, $\deg_A(f_i)=N\nu$ for every $i$. By \eqref{eq:quotient},
\begin{equation}\label{eq:Qdegree}
 \degq Q_i=R(N\nu-\deg I)=Rs\qquad(0\leqslant i\leqslant s).
\end{equation}
To obtain such an $I$, it suffices to choose $\nu$ with
$N\nu-s>\max\{N,\deg\mathfrak c\}$.
Any monic irreducible $\varpi$ of degree $N\nu-s$ then gives an
auxiliary prime distinct from $\mathfrak c$ and each $\mathfrak p_h$.

Since the $Q_i$ have the same degree, we distinguish them by
their restrictions to the $W_h$.

\begin{lemma}\label{lem:independence}
Assume $s<\ell$, $1\leqslant r\leqslant R$, and $W_h\subseteq K$
for every $h$. Evaluating the $r(s+1)$ polynomials $\tau^jQ_i$
in \eqref{eq:operator-space} on the concatenated bases of the $W_h$
gives linearly independent vectors over $K$. In particular, the
polynomials form a basis of $\Amb{K}{\phi}$.
\end{lemma}

\begin{proof}
Write $P=\sum_{i,j}z_{ij}\tau^jQ_i$ with $z_{ij}\in K$.
Since $f_i(\mathfrak p_h)\in\F_q$, Lemma~\ref{lem:localinverse} gives
\begin{equation}\label{eq:localF}
 P(x)=\sum_{j=0}^{r-1}\left(\sum_{i=0}^s z_{ij}f_i(\mathfrak p_h)\right)
       S_{\mathfrak p_h}(x)^{q^j}
 \qquad(x\in W_h).
\end{equation}
Suppose $P$ vanishes on the chosen bases. It then vanishes on each
$W_h$ by $\F_q$-linearity.
As $x$ runs through $W_h$, the argument $S_{\mathfrak p_h}(x)$
runs through an $R$-dimensional $\F_q$-space. Lemma~\ref{lem:root-dimension} and $r-1<R$ therefore give
$\sum_i z_{ij}f_i(\mathfrak p_h)=0$ for every $h,j$.

Fix $j$ and put $g_j(T)=\sum_{i=0}^s z_{ij}T^i$. If $\mathfrak p_h=\mathfrak p_{T-\alpha}$, the last identity reads
$\varpi(\alpha)g_j(\alpha)/\rho(\alpha)^\nu=0$, so $g_j(\alpha)=0$.
If none of the $\mathfrak p_h$ equals $\pinf$, $g_j$ has at least $s+1$ distinct
roots. If $\mathfrak p_h=\pinf$ for some $h$, then $f_i(\pinf)$ is $0$
for $i<s$ and $1$ for $i=s$, by monicity and the degrees in
\eqref{eq:fi}. Thus $z_{sj}=0$ and $g_j$ has at least $s$ finite
roots. In either case $g_j=0$, which proves the claim.
\end{proof}

\subsection{The space of polynomials and the parameters of the code}

Let $K/L$ be any extension containing every $W_h$ and put $n=\ell R$.
By the Chinese remainder theorem,
\begin{equation}\label{eq:W}
 W=\phi^I\!\left[\prod_{h=1}^{\ell}\mathfrak p_h\right]
  =\bigoplus_{h=1}^{\ell} W_h\subseteq K,
 \qquad \dim_{\F_q}W=n.
\end{equation}
The ordered bases of the $W_h$ concatenate to a basis of $W$.
For a finite $\F_q$-subspace $U\subseteq K$ let
$A_U(X)=\prod_{x\in U}(X-x)$. This is a monic linearized polynomial.
Indeed, $A_{\{0\}}=X$, and if $v\notin U$, then grouping the factors
by cosets of $U$ gives
\[
 A_{U+\F_q v}(X)
 =\prod_{c\in\F_q}\bigl(A_U(X)-cA_U(v)\bigr)
 = A_U(X)^q-A_U(v)^{q-1}A_U(X)
\]
whenever $A_U$ is linearized. Induction on the dimension proves the
claim. We identify $A_U$ with its twisted polynomial in $K\{\tau\}$.
In \cite[Theorem~3.1]{ChenInterpolation2026} the parameters
corresponding to $s,b$ are denoted by $t,u$.

\begin{proposition}\label{prop:torsion-interpolation}
Let $\phi,I,\mathfrak p_h,r,k$ be as in
Section~\ref{subsec:intro-construction}, and assume that $K/L$
contains all the $W_h$.
Choose any $s+1$ repair groups, numbered first, and put
$U_j=\bigoplus_{1\leqslant h\leqslant s+1,\ h\ne j}W_h$.
Then
\begin{align}
 \Amb{K}{\phi}
 &=\Span_K\{\tau^v A_{U_j}:1\leqslant j\leqslant s+1,\ 0\leqslant v<r\},
 \label{eq:chen-ambient}\\
 \Msg{K}{\phi}&=\Amb{K}{\phi}\cap\{P:\degq P\leqslant Rs+b-1\}.
 \label{eq:chen-cut}
\end{align}
On each $W_h$ the restrictions of the $A_{U_j}$ span the one-dimensional
$K$-space generated by $S_{\mathfrak p_h}$, the inverse of
$P_I|_{\phi[\mathfrak p_h]}$.

Evaluation in \eqref{eq:theoremcode} gives a $K$-linear isomorphism
from $\Msg{K}{\phi}$ onto $\C$, and both spaces have dimension $k$.
The code $\C$ has rank-locality $(r,\delta)$ and attains the bound
\eqref{eq:bound} with $d_R(\C)=(\ell-s)R-b+1$.
For each $h$, the local code $\C|_{\Gamma_h}$ is a Gabidulin
code of length $R$ and dimension $\min\{k,r\}$.
The corresponding matrix code over a finite field
$K=\F_{q^M}$ has parameters \eqref{eq:mainparams}.
\end{proposition}
\begin{proof}
Let $D_{hi}=f_i(\mathfrak p_h)$ for $1\leqslant h\leqslant s+1$
and $0\leqslant i\leqslant s$. At a finite point the row is a nonzero
multiple of a Vandermonde row. At infinity the row reads off the
coefficient of $T^s$. As in the proof of Lemma~\ref{lem:independence},
$D$ is invertible over $\F_q$. With
$B_j=\sum_{i=0}^s(D^{-1})_{ij}Q_i$, \eqref{eq:localquotient} gives
\[
 B_j|_{W_h}=\delta_{hj}S_{\mathfrak p_h}
 \qquad(1\leqslant h\leqslant s+1).
\]
Thus $B_j$ is nonzero and vanishes on $U_j$, of dimension $sR$.
Its $\tau$-degree is at most $sR$, so it is a nonzero scalar
multiple of $A_{U_j}$. On any remaining group the row of residues
is nonzero, hence so is its product with $D^{-1}$. This proves the
assertion about the restrictions. Multiplying the change-of-basis equations on the left by
$\tau^v$ raises every matrix entry to the $q^v$-th power and thus
preserves invertibility.
This proves \eqref{eq:chen-ambient}, and imposing the bound on the $\tau$-degree gives
\eqref{eq:chen-cut}.

For each $h$, the matrix whose $j$-th row is
$(A_{U_j}(\beta_v^{(h)}))_{v=1}^R$ has rank one. Indeed, the rows
are multiples of the vector obtained by applying $S_{\mathfrak p_h}$
to this basis, and at least one multiple is nonzero. Thus, over
a finite field, \cite[Theorem~3.1]{ChenInterpolation2026} applies
to the direct sum in \eqref{eq:W}. It gives the dimension $sr+b$,
optimality, and the local Gabidulin codes for the space in
\eqref{eq:chen-cut}. For $s=0$ the space consists of all linearized
polynomials of $\tau$-degree less than $b$.

We now verify the assertions over an arbitrary extension $K/L$,
including the function fields used in Section~\ref{sec:generic}.
We record the equations for the coefficients because we will
specialize them on the moduli scheme.
By Lemma~\ref{lem:independence}, evaluation on this basis is
injective on $\Amb{K}{\phi}$. It therefore induces an isomorphism
$\Msg{K}{\phi}\xrightarrow{\sim}\C$ by \eqref{eq:theoremcode}.

\emph{Dimension.}
By \eqref{eq:Qdegree}, each $P\in\Amb{K}{\phi}$ has $\tau$-degree
at most $Rs+r-1$. In the basis \eqref{eq:operator-space}, let
$\Theta$ be the matrix of the $K$-linear map taking $P$ to its
coefficients of $\tau^{Rs+b},\ldots,\tau^{Rs+r-1}$, in this order.
The coordinate columns of $\Msg{K}{\phi}$ form $\ker\Theta$.
Write $Q_i=\sum_{v=0}^{Rs}c_{i,v}\tau^v$ and put $c_{i,v}=0$
outside this range. In lexicographic order on $(i,j)$, the entries are
\begin{equation}\label{eq:coefficientmatrix}
 \Theta_{d,(i,j)}=c_{i,d-j}^{q^j}
 \qquad(Rs+b\leqslant d\leqslant Rs+r-1).
\end{equation}
If $b<r$, consider the columns indexed by $(0,j)$ for
$j=b,\ldots,r-1$. Write $c$ for the leading coefficient of $Q_0$.
The leading term of $\tau^jQ_0$ is $c^{q^j}\tau^{Rs+j}$.
Hence the indicated submatrix is upper triangular with diagonal
$c^{q^b},\ldots,c^{q^{r-1}}$, all nonzero. Thus
$\rank_K\Theta=r-b$. This also holds for $b=r$ when there are no rows.
Consequently,
\begin{equation}\label{eq:message-dimension}
 \dim_K\C=\dim_K\Msg{K}{\phi}=r(s+1)-(r-b)=sr+b=k.
\end{equation}
The dimension of $\Msg{K}{\phi}$ is the same even when $K$
does not contain all $W_h$. Indeed, one can extend $K$ to contain
them and use \eqref{eq:message-base-change}.

\emph{Local codes.}
For each $h$, Lemma~\ref{lem:localinverse} shows that the points
$S_{\mathfrak p_h}(\beta_v^{(h)})$, $1\leqslant v\leqslant R$,
belong to $K$ and are independent over $\F_q$. By \eqref{eq:localF}, the local code $\C|_{\Gamma_h}$ is contained
in the Gabidulin code of dimension $r$ on these points. Hence
$d_R(\C|_{\Gamma_h})\geqslant R-r+1=\delta$, which proves that
$\C$ has rank-locality $(r,\delta)$.

\emph{Distance.}
For $0\ne P\in\Msg{K}{\phi}$, the entries of its evaluation
vector span $P(W)$ over $\F_q$. Lemma~\ref{lem:root-dimension} gives
$\dim_{\F_q}\ker(P|_W)\leqslant\degq P\leqslant Rs+b-1$.
Since $\dim_{\F_q}W=n$, the rank weight is at least $n-Rs-b+1$.
By \eqref{eq:bound} and \eqref{eq:message-dimension}, this is also
an upper bound on the minimum rank distance, proving equality.

If $s\geqslant1$, Lemma~\ref{lem:optimallocal} gives $\dim_K(\C|_{\Gamma_h})=r$ for every $h$.
Thus $\C|_{\Gamma_h}$ equals the Gabidulin code just described. If $s=0$, then $Q_0$ is a nonzero scalar by \eqref{eq:Qdegree},
so $\Msg{K}{\phi}=\Span_K\{\tau^j:0\leqslant j<b\}$. Evaluation on any
group gives a Gabidulin code of dimension $b=k$ and distance $R-b+1$.
Thus $\dim_K(\C|_{\Gamma_h})=\min\{k,r\}$ in both cases.

Over $\F_{q^M}$, \eqref{eq:W} implies $M\geqslant n$.
Taking coordinates in an $\F_q$-basis of $\F_{q^M}$ preserves the
minimum rank distance and gives dimension $Mk$ over $\F_q$,
as in \eqref{eq:mainparams}.
\end{proof}

Over a finite field, \cite[Theorem~3.1]{ChenInterpolation2026}
therefore identifies the evaluation of \eqref{eq:chen-ambient} as
the unique $(s+1)r$-dimensional subcode of the Gabidulin code of
dimension $sR+r$ on these points for which every local code has dimension at most $r$.
For $b<r$, both constructions retain precisely the polynomials
of $\tau$-degree at most $Rs+b-1$ in this space. The uniqueness
assertion applies to the subcode of dimension $(s+1)r$ and does
not extend by this argument to arbitrary subcodes of dimension $k$.

\subsection{Changing the auxiliary ideal}

Keep $\phi$, the primes $\mathfrak p_h$, $K$, and $s,r,b$ fixed. Let $I,I'$
be two auxiliary ideals satisfying the hypotheses of Proposition~\ref{prop:torsion-interpolation}.
Write $\varpi',\nu',f'_i,Q'_i,\C'$ for the data and code for $I'$ and put
$g=f'_0/f_0\in\Frac(A)$. Then $f'_i=gf_i$ for every $i$.
Since $I=(f_0,f_s)$ and $I'=(f'_0,f'_s)$ by \eqref{eq:primeideal},
we have $gI=I'$. In particular, $g$ is a unit in the local ring
$A_{\mathfrak p_h}$ for every $h$, so its residue
$g(\mathfrak p_h)$ belongs to $\F_q^\times$.

\begin{lemma}\label{lem:auxiliaryideal-coefficients}
For any coefficients $z_{ij}\in K$, $0\leqslant i\leqslant s$,
$0\leqslant j<r$, one has
\[
 \degq\Bigl(\sum_{i,j}z_{ij}\tau^j Q'_i\Bigr)
 =\degq\Bigl(\sum_{i,j}z_{ij}\tau^j Q_i\Bigr).
\]
Thus the two polynomials satisfy the degree bound in
\eqref{eq:message-space} for exactly the same choices of the
coefficients $z_{ij}$.
\end{lemma}

\begin{proof}
By the Chinese remainder theorem choose $a\in I$ with residue $1$
at each $\mathfrak p_h$. Then $a'=ga\in I'$ has residue
$g(\mathfrak p_h)\in\F_q^\times$ at $\mathfrak p_h$.
Denote the two sums for $I,I'$ by $P,P'$, respectively.
Since $f'_i a=f_i a'$, right multiplication gives
\[
 P'P_{I'}\phi_{a}
 =\sum_{i,j} z_{ij}\tau^j\phi_{f'_i a}
 =\sum_{i,j} z_{ij}\tau^j\phi_{f_i a'}
 =P P_I\phi_{a'}.
\]
Since the twisted polynomial ring has no zero divisors,
$P=0$ exactly when $P'=0$.
For $P\ne0$, we have $\deg_A(a')-\deg_A(a)=-Nv_{P_\rho}(g)$.
This equals $N(\nu'-\nu)=\deg I'-\deg I$. Thus the difference of
the degrees of $\phi_{a'}$ and $\phi_a$ equals the difference of
the degrees of $P_{I'}$ and $P_I$.
Cancelling these contributions gives $\degq P'=\degq P$, as required.
\end{proof}

\begin{corollary}\label{cor:auxiliaryideal}
For fixed $\phi$, primes $\mathfrak p_h$, field $K$, and parameters $s,r,b$,
changing the auxiliary ideal preserves the code up to invertible
column transformations over $\F_q$ within the repair groups.
In particular, when $K$ is finite, the corresponding matrix codes are equivalent.
If $q=2$, the codes coincide when the bases of $\phi^I[\mathfrak p_h]$ and $\phi^{I'}[\mathfrak p_h]$
are obtained from the same bases of $\phi[\mathfrak p_h]$ by applying
$P_I$ and $P_{I'}$, respectively.
\end{corollary}

\begin{proof}
Let $\eta_v^{(h)}$, $1\leqslant v\leqslant R$, form an ordered
$\F_q$-basis of $\phi[\mathfrak p_h]$. Use the bases
$\beta_v^{(h)}=P_I(\eta_v^{(h)})$ and
$\beta_v^{\prime(h)}=P_{I'}(\eta_v^{(h)})$
given by Lemma~\ref{lem:localinverse}. For $P,P'$ formed from
the same coefficients as in Lemma~\ref{lem:auxiliaryideal-coefficients},
evaluate $P'P_{I'}\phi_{a}=P P_I\phi_{a'}$ at $\eta_v^{(h)}$.
Since $a$ and $a'$ act on $\phi[\mathfrak p_h]$ by $1$ and
$g(\mathfrak p_h)$, respectively, $\F_q$-linearity gives
$P'(\beta_v^{\prime(h)})=g(\mathfrak p_h)P(\beta_v^{(h)})$.
By the lemma $P$ and $P^\prime$ range over the respective spaces of polynomials. Hence
\[
 \C'=\C\operatorname{diag}\bigl(g(\mathfrak p_1)I_R,\ldots,
                                g(\mathfrak p_\ell)I_R\bigr).
\]
When $q=2$ all these scalars are $1$. Any other choice of bases
amounts to an invertible change of columns within each group.
\end{proof}

\subsection{Fields of definition}

\begin{proposition}\label{prop:splitting}
Suppose $L=\F_{q^m}$ and $\phi$ is defined over $L$. Let $t_0$
be the least common multiple of the orders of $x\mapsto x^{q^m}$
on the spaces $\phi[\mathfrak p_h]$, $1\leqslant h\leqslant\ell$.
For $t\geqslant1$, the field $\F_{q^{mt}}$ contains every $W_h$
exactly when $t_0\mid t$.
Thus $\F_{q^{mt_0}}$ is the smallest extension of $L$ containing
all $W_h$, independently of $k$ and $I$. Moreover, if
$p=\operatorname{char}\F_q$, then $t_0$ divides
\begin{equation}\label{eq:uniformE}
 E_R(q)=p^{\lceil\log_p R\rceil}\lcm_{1\leqslant j\leqslant R}(q^j-1).
\end{equation}
\end{proposition}

\begin{proof}
The $q^m$-power Frobenius preserves $\phi[\mathfrak p_h]$ and $W_h$
and commutes with $P_I$, since $\phi$ and $P_I$ are defined over $L$.
Its two restrictions are conjugate by Lemma~\ref{lem:localinverse}.
The fixed field of its $t$-th power is $\F_{q^{mt}}$, proving the
equivalence and the minimality assertion.

Each restriction is represented by a matrix in $\GL_R(\F_q)$.
Every eigenvalue belongs to $\F_{q^j}^\times$ for some $j\leqslant R$,
as its minimal polynomial divides the characteristic polynomial.
Raising the matrix to the power $\lcm_{1\leqslant j\leqslant R}(q^j-1)$
therefore gives $I_R+B$ with $B^R=0$. For $e=\lceil\log_p R\rceil$
we have $(I_R+B)^{p^e}=I_R+B^{p^e}=I_R$. This proves the divisibility.
\end{proof}

\section{Recovery of the evaluation points and matrix equivalence}\label{subsec:recover}

For $k<\ell r$, the code determines the one-dimensional
$K$-subspace of $K^n$ spanned by the vector of evaluation points.
We will use this fact to determine the right idealizer and to
count equivalence classes. We use sums and intersections of Frobenius conjugates, as
in \cite[Section~3]{NPH2020}. For the corresponding intersection
property of Gabidulin codes see also
\cite[Lemma~4.1]{LiebholdNebe2016}.

\subsection{Sums and intersections of Frobenius conjugates}

Let $K$ be perfect. For $x\in K^n$ with $\F_q$-linearly independent entries and a $K$-linear code $\mathscr B$ put
\begin{align*}
 \GG_j(x)&=\Span_K\{x^{[v]}:0\leqslant v<j\},\qquad \GG_0(x)=0,\\
 \cS_h(\mathscr B)&=\sum_{v=0}^{h}\mathscr B^{[v]},\qquad
 \cI_h(\mathscr B)=\bigcap_{v=0}^{h}\mathscr B^{[-v]} .
\end{align*}
Let $\bvec$ be the vector obtained by concatenating the ordered bases
of the $W_h$ in \eqref{eq:W}. In this section $H$ indexes a sum
of Frobenius conjugates and $L$ denotes its dimension. Put
\begin{equation}\label{eq:recovery-indices}
 \epsilon=\begin{cases}0&\text{if }b=r,\\1&\text{if }b<r,\end{cases}
 \qquad H=R-b-\epsilon,\qquad L=(s+1)R-\epsilon .
\end{equation}

\begin{proposition}\label{prop:recovery}
For the code of Proposition~\ref{prop:torsion-interpolation},
\begin{equation}\label{eq:recover-sum}
 \cS_H(\C)=\GG_L(\bvec).
\end{equation}
If $k<\ell r$, then $L<n$ and
\begin{equation}\label{eq:recover-line}
 \cI_{L-1}\bigl(\cS_H(\C)\bigr)=K\bvec.
\end{equation}
\end{proposition}

\begin{proof}
Raising every entry of the evaluation vector of $P$ to the
$q^v$-th power gives the evaluation vector of $\tau^vP$. Thus $Rs+b-1+H=L-1$ gives the inclusion into
$\GG_L(\bvec)$. Lemma~\ref{lem:independence} with $r=R$ shows that the rows obtained
from $\tau^jQ_i$ with $0\leqslant i\leqslant s$ and
$0\leqslant j<R$ are independent. For $j<b$ all these polynomials belong to $\Msg{K}{\phi}$.
Taking the $q^v$-th powers of their evaluation vectors for
$0\leqslant v\leqslant H$ gives all the rows with $0\leqslant j\leqslant R-1-\epsilon$. For $b=r$
they already give $L$ rows.

Suppose $b<r$, and write $c_i$ for the leading coefficient of $Q_i$.
Then the polynomials
\[
 \sum_{i=0}^s z_i\tau^bQ_i,\qquad
 \sum_{i=0}^s z_ic_i^{q^b}=0,
\]
form an $s$-dimensional subspace of $\Msg{K}{\phi}$. Indeed, the
condition cancels the coefficient of $\tau^{Rs+b}$, and
$c_0\ne0$. Evaluate a basis of this subspace and raise each entry to
the $q^H$-th power. The resulting $s$ rows are linearly independent
and lie in the span of the rows with $j=R-1$, since $b+H=R-1$ and Frobenius
is an automorphism. They are independent of the preceding rows.
The total dimension is at least $(s+1)(R-1)+s=L$, including when
$s=0$. This proves \eqref{eq:recover-sum}.

Equality $L=n$ holds exactly when $s=\ell-1$ and $b=r$. For
$1\leqslant j<n$ the $j+1$ rows $x^{[-1]},x,\ldots,x^{[j-1]}$
are linearly independent by Lemma~\ref{lem:root-dimension} applied after raising each entry to the $q$-th power. Hence
$\GG_j(x)\cap\GG_j(x)^{[-1]}=\GG_{j-1}(x)$. The recursion
$\cI_{v+1}(\mathscr B)=\cI_v(\mathscr B)\cap\cI_v(\mathscr B)^{[-1]}$
gives \eqref{eq:recover-line}.
\end{proof}

The proof of \eqref{eq:recover-sum} uses only the common degree
$Rs$, the linear independence of the evaluation vectors of $\tau^jQ_i$ for $0\leqslant j<R$ and $0\leqslant i\leqslant s$, and the degree bound in Definition~\ref{def:message}. We will use
it with other polynomials satisfying these conditions.

\subsection{The right idealizer and the span of the evaluation points}

For $W=\Span_{\F_q}\{\beta_1,\ldots,\beta_n\}$ define
\[
 \Mult(W)=\{\lambda\in K:\lambda W\subseteq W\}.
\]
The subring $\Mult(W)$ of $K$ is a finite field. Indeed,
for any $0\ne w\in W$ the map $\lambda\mapsto\lambda w$ embeds
$\Mult(W)$ into the finite set $W$. Every nonzero element of
$\Mult(W)$ maps $W$ bijectively onto itself.

\begin{corollary}\label{cor:mult-embedding}
Suppose $k<\ell r$. There is an injective unital $\F_q$-algebra map
\begin{equation}\label{eq:mult-embedding}
 \mathcal R(\C)\longrightarrow\Mult(W),\qquad
 B\longmapsto\lambda_B,\qquad \bvec B=\lambda_B\bvec.
\end{equation}
Over $\F_{q^M}$ the right idealizer is a field of order $q^z$ for
some $z\mid\gcd(M,n)$.
\end{corollary}
\begin{proof}
For any $Y\in\Mat_n(\F_q)$, the inclusion
$\mathscr B Y\subseteq\mathscr D$ implies
\begin{equation}\label{eq:recover-functor}
 \cI_j(\cS_h(\mathscr B))Y\subseteq\cI_j(\cS_h(\mathscr D)).
\end{equation}
Indeed, right multiplication commutes with each Frobenius power,
distributes over sums, and maps an intersection into the intersection
of the images. Apply this to $Y=B$ and $\mathscr B=\mathscr D=\C$.
Equation~\eqref{eq:recover-line} gives a unique $\lambda_B$.
It acts on $W$ by $B$ in the displayed basis. Linear independence
of the entries of $\bvec$ makes the map injective, and multiplication
of matrices corresponds to multiplication of scalars. The image is
a finite subring of a field containing $1$, hence a field. Both
$W$ and $\F_{q^M}$ are vector spaces over this image in the finite
field case. If $K$ is imperfect, one can apply this
argument after extension to an algebraic closure. The right
idealizer is unchanged by \eqref{eq:generalidealizertest}, and
$\lambda_B$ is already in $K$ since it is a ratio of entries of
$\bvec B$ and $\bvec$.
\end{proof}

\subsection{The effect of matrix equivalence on the evaluation points}

An arbitrary change of basis on the left of a matrix need not be
linear over the extension field. The linearity of the two codes
over that field allows us to extract a single Frobenius power
from this change of basis.

\begin{proposition}\label{prop:matrix-recovery}
Let $\mathscr B,\mathscr D\subseteq K^n$ be $K$-linear codes over
$K=\F_{q^M}$. If the corresponding matrix codes are equivalent, then
$\mathscr D=\mathscr B^{[j]}V$ for some $0\leqslant j<M$ and
$V\in\GL_n(\F_q)$. In particular, if both codes satisfy
\eqref{eq:recover-line} with the same $H,L$ and evaluation vectors $\bvec,\bvec'$,
then
\begin{equation}\label{eq:tuple-equivalence}
 \bvec'=\mu\bvec^{[j]}V,\qquad W'=\mu W^{[j]}
 \quad\text{for some }\mu\in K^\times,
\end{equation}
where $W,W'$ are the spans of the corresponding entries over $\F_q$.

For two codes of \eqref{eq:theoremcode} with the same
$q,M,\ell,R,r,k$ and $k<\ell r$, let $\mathfrak M,\mathfrak M'$
be their respective spaces of linearized polynomials. Their matrix
codes are equivalent if and only if there exist $0\leqslant j<M$
and $\mu\in K^\times$ such that
\begin{equation}\label{eq:equiv-criterion}
 W'=\mu W^{[j]}\quad\text{and}\quad
 \{P(\mu X):P\in\mathfrak M'\}=\mathfrak M^{[j]}.
\end{equation}
Here $\mathfrak M^{[j]}$ is obtained by raising the coefficients
of every polynomial in $\mathfrak M$ to the $q^j$-th power.
\end{proposition}
\begin{proof}
In the chosen $\F_q$-bases of $K$, the matrix acting on the left
acts on each column by an invertible $\F_q$-linear map
$U(x)=\sum_{i=0}^{M-1}u_ix^{q^i}$ on $K$. This representation follows
from linear independence of the maps $x\mapsto x^{q^i}$ for $0\leqslant i<M$ and a dimension
count. Let $V$ be the matrix acting on the right. For any $c\in\mathscr B$ and
$\lambda\in K$ we have
\[
 U(\lambda c)V=\sum_{i=0}^{M-1}u_i\lambda^{q^i}c^{[i]}V\in\mathscr D.
\]
Pass to $K^n/\mathscr D$ and take coordinates in a $K$-basis.
Each resulting polynomial in $\lambda$ has degree less than $q^M$
and vanishes on $K$. Its coefficients therefore vanish separately.
Writing $\overline{w}$ for the class of $w$ in the quotient, we obtain
\[
 u_i\,\overline{c^{[i]}V}=0
 \qquad (0\leqslant i<M,\ c\in\mathscr B).
\]
Since $U$ is invertible, we can fix $j$ with $u_j\ne0$.
This $j$ works for all $c$, so
$\mathscr B^{[j]}V\subseteq\mathscr D$. The dimensions agree.
Indeed, the original matrix equivalence preserves dimension over
$\F_q$, and both dimensions over $\F_q$ equal $M$ times the
corresponding dimensions over $K$. Thus
$\mathscr D=\mathscr B^{[j]}V$.
Since $V$ is invertible over $\F_q$, right multiplication by $V$
commutes with Frobenius, sums, and intersections of subspaces.
When both codes satisfy \eqref{eq:recover-line} for the same $H,L$,
applying $\cI_{L-1}\cS_H$ to the code equality gives
$K\bvec'=K\bvec^{[j]}V$. Both vectors are nonzero, so
$\bvec'=\mu\bvec^{[j]}V$ for some $\mu\in K^\times$.
Taking the $\F_q$-span of the entries gives $W'=\mu W^{[j]}$
because $V$ is invertible over $\F_q$. This proves
\eqref{eq:tuple-equivalence}.

For the last assertion suppose first that the matrix codes are
equivalent. By Proposition~\ref{prop:recovery} the indices $H,L$
are the same for both codes. Choose $j,V,\mu$ as above and set
$x=\bvec^{[j]}V$. Its entries are an $\F_q$-basis of $W^{[j]}$.
For $Q\in\mathfrak M$, the evaluation of $Q^{[j]}$ on $x$ is
$Q(\bvec)^{[j]}V$ by $\F_q$-linearity. Since $\bvec'=\mu x$,
the equality $\mathscr D=\mathscr B^{[j]}V$ says that the two
polynomial spaces in \eqref{eq:equiv-criterion} have the same
image under evaluation on $x$. Every polynomial in their sum has
$\tau$-degree at most $sR+b-1<n$. Evaluation on $x$ is injective
on that sum by Lemma~\ref{lem:root-dimension}. This proves the
second equality in \eqref{eq:equiv-criterion}.

Conversely, the first equality in \eqref{eq:equiv-criterion}
makes the entries of $\mu^{-1}\bvec'$ and $\bvec^{[j]}$ two
$\F_q$-bases of the same space. Choose $V\in\GL_n(\F_q)$ taking
the latter basis to the former, so that
$\mu^{-1}\bvec'=\bvec^{[j]}V$. Put $x=\bvec^{[j]}V$. Evaluating
the second equality on $x$ with this same $j$ and $\mu$ gives
\[
 \begin{aligned}
 \mathscr D
 &=\{P(\mu x):P\in\mathfrak M'\}
   =\{Q^{[j]}(x):Q\in\mathfrak M\}\\
 &=\{Q(\bvec)^{[j]}V:Q\in\mathfrak M\}
   =\mathscr B^{[j]}V .
 \end{aligned}
\]
The
map $z\mapsto z^{q^j}$ on $K$ is invertible and $\F_q$-linear,
so it gives an allowed left multiplication in matrix coordinates.
Together with $V$ this proves equivalence.
\end{proof}

When $k\leqslant r$, we have $s=0$ and $b=k$. In this case
$Q_0$ has $\tau$-degree zero, so both $\mathfrak M$ and $\mathfrak M'$
are the full $K$-space spanned by $X,X^q,\ldots,X^{q^{k-1}}$.
Raising the coefficients to the $q^j$-th power preserves this space,
and substitution of $\mu X$ for $X$ multiplies each basis element
$X^{q^i}$ by the nonzero scalar $\mu^{q^i}$. Thus the second equality
in \eqref{eq:equiv-criterion} holds for every $j$ and $\mu\ne0$.
The condition for equivalence reduces to $W'=\mu W^{[j]}$.

This is the orbit condition in the classification of Gabidulin
codes by Schmidt and Zhou \cite[Theorem~3.1]{SchmidtZhou2018}
for Frobenius step one. Their subspace dimension and extension
degree are $n$ and $M$ in our notation, and $k<n\leqslant M$.
Their definition of equivalence also allows translations,
automorphisms of the base field, and transposition in the square
case \cite[Definition~1.1]{SchmidtZhou2018}. For linear codes a
translation can be omitted, since the translated space contains zero.
Our proof uses only the two matrix multiplications of
Definition~\ref{def:rightidealizer}.

For $r<k<\ell r$, the same pair $(j,\mu)$ must satisfy both
equalities in \eqref{eq:equiv-criterion}. Section~S4 of the
supplement exhibits a pair that satisfies the first equality but
fails the second. In counting classes we will use only the
necessary condition \eqref{eq:tuple-equivalence}.

\section{\texorpdfstring{Right idealizers under the substitution $\tau\mapsto\tau^a$}{Right idealizers after replacing tau by its a-th power}}\label{sec:inequivalence}

Let $K_0=\F_{q^{M_0}}$, and let $a\geqslant1$ satisfy
$a\equiv1\pmod{M_0}$. In a fixed algebraic closure of $\F_q$, put
$E_a=\F_{q^a}$ and $K_a=K_0E_a=\F_{q^{aM_0}}$.
The congruence has two consequences. First, $K_0$ and $E_a$ are linearly
disjoint over $\F_q$ since $\gcd(a,M_0)=1$. Second, the maps
$x\mapsto x^{q^a}$ and $x\mapsto x^q$ agree on $K_0$. The first fact
allows us to compute the right idealizer by linear equations over $\F_q$.
The second explains why two consecutive Frobenius conjugates occur
in these equations and why $\tau\mapsto\tau^a$ respects multiplication
in $K_0\{\tau\}$.

\subsection{Right idealizers of spaces of linear maps}

Now fix a $K_0$-linear code $\mathscr B\subseteq K_0^{n_0}$ of dimension
$k_0$ with generator matrix $G_0$. With the Frobenius notation
of Section~\ref{subsec:twisted-polynomials}, for $j\in\mathbb Z$ we have
$\mathscr B^{[j]}=\{w^{[j]}:w\in\mathscr B\}$.
Write $\mathscr B_{K_a}=\Span_{K_a}\mathscr B$.
We keep codewords as rows and use columns $x\in E_a^{n_0\times1}$
as arguments of maps. Define a $K_a$-linear space of $\F_q$-linear
maps from $E_a^{n_0\times1}$ to $K_a$ by
\begin{equation}\label{eq:mapgrowth}
 \mathcal L_a(\mathscr B)=
 \left\{x\longmapsto\sum_{j=0}^{a-1}c_j G_0^{[j]}x^{[j]}:
          c_j\in K_a^{1\times k_0}\right\}.
\end{equation}
Its right idealizer consists of the $\F_q$-linear endomorphisms
$B$ of $E_a^{n_0\times1}$ for which $f\circ B$ belongs to
$\mathcal L_a(\mathscr B)$ for every $f\in\mathcal L_a(\mathscr B)$.
To see the relation with matrix codes, choose an ordered $\F_q$-basis
$u_1,\ldots,u_{an_0}$ of the domain. Write $B(u_j)=\sum_i u_i A_{ij}$.
Then $f(B(u_j))=\sum_i f(u_i)A_{ij}$ by $\F_q$-linearity.
Evaluation on the basis determines $f$. Thus $B\mapsto A$ identifies
this ring with the right idealizer of the evaluation code in
Definition~\ref{def:rightidealizer}.

\begin{lemma}\label{lem:frobenius-coefficients}
The rows $c_j$ in \eqref{eq:mapgrowth} are unique, and
$\dim_{K_a}\mathcal L_a(\mathscr B)=ak_0$. Every $\F_q$-linear endomorphism
$B$ of $E_a^{n_0\times1}$ has a unique expansion
\begin{equation}\label{eq:Brepresentation}
 B(x)=\sum_{h=0}^{a-1}B_hx^{[h]},\qquad B_h\in\Mat_{n_0}(E_a).
\end{equation}
\end{lemma}

\begin{proof}
The functions $t\mapsto t^{q^j}$ on $E_a$ for $0\leqslant j<a$ are
independent over $K_a$, since a nonzero linear combination has
degree at most $q^{a-1}<|E_a|$. Testing a map
$\sum_j w_jx^{[j]}$ on each coordinate axis therefore determines
all rows $w_j$ uniquely. In \eqref{eq:mapgrowth}, each
$w_j=c_jG_0^{[j]}$ determines $c_j$ because $G_0^{[j]}$ has full row
rank. This proves the dimension formula.

Over $E_a$, these $a$ functions form a basis of
$\operatorname{End}_{\F_q}(E_a)$, which has dimension $a$ over
$E_a$ \cite[Section~2.2.1]{SheekeyVandeVoorde2020}. Writing each component of $x\mapsto B(xe_i)$ in this basis for every standard basis vector $e_i$ gives
\eqref{eq:Brepresentation}.
\end{proof}

\begin{lemma}\label{lem:idealizer-preservation}
An endomorphism $B$ as in \eqref{eq:Brepresentation} belongs to
$\mathcal R(\mathcal L_a(\mathscr B))$ exactly when
\begin{equation}\label{eq:coefficientcondition}
 \mathscr B_{K_a}^{[j]} B_h^{[j]}
 \subseteq\mathscr B_{K_a}^{[(j+h)\bmod a]}
 \qquad(0\leqslant j,h<a).
\end{equation}
\end{lemma}

\begin{proof}
In \eqref{eq:mapgrowth} the coefficient of $x^{[j]}$ ranges
independently over $\mathscr B_{K_a}^{[j]}$. It suffices to test
$f(x)=wx^{[j]}$ for $w$ in this row space. In the composition
$f\circ B$, the term indexed by $h$ is $wB_h^{[j]}x^{[j+h]}$.
As $h$ varies, $j+h$ runs through each residue class modulo $a$
once. Since $x^{[a]}=x$, we may reduce these indices modulo $a$.
Uniqueness of the coefficients in \eqref{eq:mapgrowth} now gives
\eqref{eq:coefficientcondition}.
\end{proof}

Set $\mathcal T_0=\mathcal R(\mathscr B)$. For $h\geqslant1$ define
\begin{equation}\label{eq:idealizer-transporter-spaces}
 \mathcal T_h=\{Y\in\Mat_{n_0}(\F_q):
  \mathscr B Y\subseteq\mathscr B^{[h]}\cap\mathscr B^{[h-1]}\}.
\end{equation}
We write $E_a\mathcal T_h$ for the $E_a$-span of $\mathcal T_h$
in $\Mat_{n_0}(E_a)$.

\Needspace{5\baselineskip}
\begin{proposition}\label{prop:general-idealizer}
For every $K_0$-linear code $\mathscr B$ and every positive integer
$a\equiv1\pmod{M_0}$, the right idealizer and its dimension are
\begin{align}
 \mathcal R(\mathcal L_a(\mathscr B))
 &=\left\{x\longmapsto\sum_{h=0}^{a-1}B_hx^{[h]}:
 B_h\in E_a\mathcal T_h\right\},\label{eq:exact-substitution-idealizer}\\
 \dim_{\F_q}\mathcal R(\mathcal L_a(\mathscr B))
 &=a\sum_{h=0}^{a-1}\dim_{\F_q}\mathcal T_h.
 \label{eq:idealizer-dimension-formula}
\end{align}
Suppose $\mathcal R(\mathscr B)=\F_q I_{n_0}$. Then the maps
$x\mapsto\lambda x$ with $\lambda\in E_a$ exhaust the right idealizer
of $\mathcal L_a(\mathscr B)$ exactly when $\mathcal T_h=0$ for
every $1\leqslant h<a$.
\end{proposition}

\begin{proof}
Applying $[-j]$ to \eqref{eq:coefficientcondition} gives
\begin{equation}\label{eq:two-transporter-conditions}
 \mathscr B_{K_a} B_h\subseteq
 \begin{cases}
  \mathscr B_{K_a}^{[h]},&j+h<a,\\
  \mathscr B_{K_a}^{[h-a]},&j+h\geqslant a.
 \end{cases}
\end{equation}
For $h=0$ only the first inclusion occurs. For $1\leqslant h<a$
both occur, at $j=0$ and $j=a-h$, respectively. The powers $[h-a]$
and $[h-1]$ agree on $K_0$, hence on the entries of $G_0$.
Consequently the two target spaces for $h>0$ are the $K_a$-spans
of $\mathscr B^{[h]}$ and $\mathscr B^{[h-1]}$.

Take an $\F_q$-basis $\epsilon_1,\ldots,\epsilon_a$ of $E_a$.
By linear disjointness this is also a $K_0$-basis of $K_a$.
Write $B_h=\sum_{v=1}^{a}\epsilon_vY_{h,v}$ with
$Y_{h,v}\in\Mat_{n_0}(\F_q)$.
For any $K_0$-subspace $\mathscr D\subseteq K_0^{n_0}$, we have
$\Span_{K_a}\mathscr D=\bigoplus_v\epsilon_v\mathscr D$ as
$K_0$-spaces. Testing the inclusions in
\eqref{eq:two-transporter-conditions} on the rows of $G_0$ and
comparing the coefficients of $\epsilon_v$ therefore gives exactly
$Y_{h,v}\in\mathcal T_h$ for all $h,v$. This proves
\eqref{eq:exact-substitution-idealizer}. The matrices $Y_{h,v}$
can be chosen independently, so uniqueness in
\eqref{eq:Brepresentation} gives \eqref{eq:idealizer-dimension-formula}.
When $\mathcal T_0=\F_q I_{n_0}$, the possible values of $B_0$
are precisely the matrices $\lambda I_{n_0}$ for $\lambda\in E_a$.
This proves the final assertion.
\end{proof}

For $h\geqslant1$, the space $\mathcal T_h$ consists of the matrices
over $\F_q$ that send every codeword into the intersection of
two consecutive Frobenius conjugates. For the codes in
\eqref{eq:theoremcode}, only the zero matrix has this property. The proof uses the whole vector of evaluation
points when $k<\ell r$ and one vector for each repair group at
the endpoint $k=\ell r$.

\begin{lemma}\label{lem:all-transports}
For every code of Proposition~\ref{prop:torsion-interpolation} over a finite field,
$\mathcal T_h=0$ for every $h\geqslant1$, with
$\mathscr B=\C$ in \eqref{eq:idealizer-transporter-spaces}.
\end{lemma}
\begin{proof}
Use the notation of Proposition~\ref{prop:torsion-interpolation}. Let
$Y\in\mathcal T_h$. First suppose $k<\ell r$. Apply
\eqref{eq:recover-functor} separately to the inclusions of $\C Y$ in
$\C^{[h]}$ and $\C^{[h-1]}$. By \eqref{eq:recover-line},
\[
 K\bvec Y\subseteq K\bvec^{[h]}\cap K\bvec^{[h-1]}=0.
\]
Indeed, $\bvec^{[h]}$ and $\bvec^{[h-1]}$ are linearly
independent since $n\geqslant2$ and the entries of $\bvec$ are
linearly independent over $\F_q$. Thus $\bvec Y=0$, which forces
$Y=0$ since $Y$ has entries in $\F_q$.

If $k=\ell r$, each local code has dimension $r$. Their direct
product contains $\C$ and has dimension $k$, so it equals $\C$.
For each $i$, write the evaluation points of the Gabidulin code
$\C|_{\Gamma_i}$ as a row vector $\gamma_i$ and extend it by zero
outside $\Gamma_i$. Intersections of direct products with this
partition can be computed separately on each $\Gamma_i$. Since
$r<R$, the intersection formula for Gabidulin codes in the proof
of Proposition~\ref{prop:recovery} gives
$\cI_{r-1}(\C)=\bigoplus_i K\gamma_i$. For each $i$ the vectors
$\gamma_i^{[h]}$ and $\gamma_i^{[h-1]}$ are linearly independent
because the $R$ entries on $\Gamma_i$ are independent over
$\F_q$ and $R\geqslant2$. Thus the two consecutive Frobenius
conjugates of the direct sum intersect trivially. Applying
\eqref{eq:recover-functor} with $\cI_{r-1}$ and $\cS_0$ gives
$\gamma_iY=0$ for each $i$. Every row of $Y$ indexed by
$\Gamma_i$ therefore vanishes, so $Y=0$.
\end{proof}

\subsection{Torsion points and linearized polynomials after substitution}

We now take $\mathscr B=\C_0$, the code of Proposition~\ref{prop:torsion-interpolation}
associated with a rank-$R_0$ Drinfeld module $\phi_0$ over
$L_0\subseteq K_0$. Its length is $n_0=\ell R_0$, its dimension
over $K_0$ is $k_0=sr_0+b_0$ with $1\leqslant b_0\leqslant r_0$,
and its minimum rank distance is $d_0=(\ell-s)R_0-b_0+1$.
We keep $A$, $I$ and the primes $\mathfrak p_h$ fixed.
For $\phi_0$, let $P_I$ be the isogeny associated with $I$ and let $Q_i$ satisfy $\phi_{0,f_i}=Q_iP_I$ as in \eqref{eq:fi}. Let $\iota_a$ be the substitution
on $K_0\{\tau\}$ sending $\sum_j c_j\tau^j$ to $\sum_j c_j\tau^{aj}$.
Thus $\phi^{(a)}_f=\iota_a(\phi_{0,f})$ for $f\in A$.

\begin{lemma}\label{lem:substituted-module}
The map $\iota_a$ is an injective ring homomorphism with
$\deg_\tau\iota_a(P)=a\deg_\tau P$ for $P\ne0$.
The Drinfeld module $\phi^{(a)}$ over $L_0$ has rank $R=aR_0$
and the same $A$-characteristic as $\phi_0$.
The monic isogeny associated with $I$ for $\phi^{(a)}$ is
$\iota_a(P_I)$, with target $(\phi^{(a)})^I=\iota_a\circ\phi_0^I$.
Right division of $\phi^{(a)}_{f_i}$ by $\iota_a(P_I)$ gives the
quotient $\iota_a(Q_i)$ of $\tau$-degree $Rs$.
\end{lemma}

\Needspace{6\baselineskip}
\begin{proof}
For every $c\in K_0$, we have $\tau^a c=c^{q^a}\tau^a=c^q\tau^a$.
Thus $\iota_a$ respects the defining relation of the twisted
polynomial ring and fixes $K_0$. The distinct exponents $aj$
give injectivity and the degree formula. The coefficients still lie
in $L_0$ for each $\phi^{(a)}_f$, and the coefficient of $\tau^0$
is unchanged. This proves the assertions on rank and characteristic.

By Definition~\ref{def:idealisogeny}, $P_I$ is a finite sum
$\sum_{f\in S}U_f\phi_{0,f}$ with $S\subseteq I$ and
$U_f\in L_0\{\tau\}$. Also, $\phi_{0,f}=Q(f)P_I$ for every $f\in I$.
Applying $\iota_a$ to these identities gives both inclusions in
\[
 L_0\{\tau\}\iota_a(P_I)
 =\sum_{f\in I} L_0\{\tau\}\phi^{(a)}_f .
\]
Since $\iota_a(P_I)$ is monic, it is the required generator.
Applying $\iota_a$ to \eqref{eq:idealaction} and \eqref{eq:fi}
gives the target and the quotients. Their degrees follow from
$\deg_\tau Q_i=R_0s$ in \eqref{eq:Qdegree}.
\end{proof}

For $1\leqslant h\leqslant\ell$, put
$W_h=\phi_0^I[\mathfrak p_h]\subseteq K_0$ and
$W_h^{(a)}=(\phi^{(a)})^I[\mathfrak p_h]$.
Concatenate the ordered $\F_q$-bases of $W_1,\ldots,W_\ell$ used for
$\C_0$ to obtain $\beta_1,\ldots,\beta_{n_0}$. Fix $\alpha\in E_a$
of degree $a$ over $\F_q$.

\begin{lemma}\label{lem:substituted-repair-spaces}
For each $h$ we have $W_h^{(a)}=\Span_{E_a}W_h\subseteq K_a$.
The elements $\alpha^t\beta_v$ with $1\leqslant v\leqslant n_0$
and $0\leqslant t<a$, ordered first by $v$ and then by $t$,
form an $\F_q$-basis of $\bigoplus_h W_h^{(a)}$. The points with
$\beta_v\in W_h$ form the basis for the $h$-th repair group.
\end{lemma}

\begin{proof}
For $P\in K_0\{\tau\}$ the map defined by $\iota_a(P)$ on the
algebraic closure is $E_a$-linear, since every power $[aj]$ fixes
$E_a$. On $K_0$ it agrees with $P$ because $[aj]=[j]$ there.
Taking $P=(\phi_0^I)_f$ for $f\in\mathfrak p_h$ and applying
Lemma~\ref{lem:substituted-module} gives
$\Span_{E_a}W_h\subseteq W_h^{(a)}$.

By \eqref{eq:W}, the $\beta_v$ are independent over $\F_q$.
Linear disjointness of $K_0$ and $E_a$ gives independence over
$E_a$. Hence $\Span_{E_a}W_h$ has $\F_q$-dimension $aR_0$.
The same holds for $W_h^{(a)}$ because $\mathfrak p_h$ has degree
one and is prime to the characteristic. The two spaces are therefore
equal. Expanding the coefficients in the basis
$1,\alpha,\ldots,\alpha^{a-1}$ of $E_a$ gives the asserted basis.
\end{proof}

Choose a $K_0$-basis $F_1,\ldots,F_{k_0}$ of
$\Msg{K_0}{\phi_0}$ in Definition~\ref{def:message}, with
$r=r_0$ and $b=b_0$. For $\phi^{(a)}$ use $r=ar_0$ and $b=ab_0$.
These choices keep the integer $s$ in \eqref{eq:kdecomp} unchanged.

\begin{lemma}\label{lem:substituted-message-basis}
For the Drinfeld module $\phi^{(a)}$ we have
\begin{equation}\label{eq:generalmessagegrowth}
 \Msg{K_a}{\phi^{(a)}}=
 \Span_{K_a}\{\,\tau^j\iota_a(F_i):
          0\leqslant j<a,\ 1\leqslant i\leqslant k_0\,\}.
\end{equation}
The $ak_0$ displayed polynomials form a basis.
\end{lemma}

\begin{proof}
Each $F_i$ is a linear combination of $\tau^v Q_m$ for
$0\leqslant v<r_0$, $0\leqslant m\leqslant s$. For $c\in K_0$ and
$0\leqslant j<a$, we have
$\tau^j\iota_a(c\tau^v Q_m)=c^{q^j}\tau^{av+j}\iota_a(Q_m)$.
Since $av+j<ar_0$, this puts $\tau^j\iota_a(F_i)$ in
$\Amb{K_a}{\phi^{(a)}}$.
It satisfies the degree restriction because
\[
 \deg_\tau\bigl(\tau^j\iota_a(F_i)\bigr)
 =a\deg_\tau F_i+j
 \leqslant a(R_0s+b_0-1)+a-1=Rs+b-1.
\]

For each $j$, the exponents of $\tau^j\iota_a(F_i)$ are all
congruent to $j$ modulo $a$. Thus it suffices to check independence
for fixed $j$. Write $F_i=\sum_v f_{iv}\tau^v$, padding with zeros
to the same degree. In the columns indexed by $av+j$, the
coefficient matrix is $(f_{iv}^{q^j})_{i,v}$. A nonzero
$k_0\times k_0$ minor of $(f_{iv})_{i,v}$ remains nonzero under
$[j]$ and extension to $K_a$. This proves independence.
By \eqref{eq:message-dimension}, $\Msg{K_a}{\phi^{(a)}}$ has dimension
$sr+b=a(sr_0+b_0)=ak_0$, which proves \eqref{eq:generalmessagegrowth}.
\end{proof}

Take $G_0=(F_i(\beta_v))_{i,v}$ as generator matrix for $\C_0$.
Over $K_a$ the code of Theorem~\ref{thm:generalgrowth} is
$\C_{a,1}$. We express its generator matrix in terms of $G_0$.

\begin{lemma}\label{lem:substituted-evaluation-action}
In the bases of Lemmas~\ref{lem:substituted-repair-spaces} and
\ref{lem:substituted-message-basis}, the code $\C_{a,1}$ has
generator matrix $G_a$ with entries
\begin{equation}\label{eq:growthmatrixgeneral}
 (G_a)_{(j,i),(v,t)}
 =\alpha^{t q^j}(G_0)_{iv}^{q^j},
 \qquad
 \substack{0\leqslant j,t<a,\\
 1\leqslant i\leqslant k_0,\ 1\leqslant v\leqslant n_0.}
\end{equation}
In these coordinates its right idealizer is given by
Proposition~\ref{prop:general-idealizer} with $\mathscr B=\C_0$.
In particular, if $\mathcal R(\C_0)=\F_q I_{n_0}$, then
$\mathcal R(\C_{a,1})$ consists of the matrices of multiplication
by $\lambda\in E_a$ on $\bigoplus_h W_h^{(a)}$.
\end{lemma}

\begin{proof}
By Lemma~\ref{lem:substituted-repair-spaces}, the map
$\eta(x)=\sum_v x_v\beta_v$ is an $E_a$-linear isomorphism from
$E_a^{n_0\times1}$ onto $\bigoplus_h W_h^{(a)}$.
The map defined by $\iota_a(F_i)$ is $E_a$-linear
and agrees with $F_i$ on the $\beta_v$. Hence
\[
 \bigl(\tau^j\iota_a(F_i)\bigr)(\eta(x))
   =\left(\sum_v x_v F_i(\beta_v)\right)^{q^j}
   =\sum_v (G_0)_{iv}^{q^j}x_v^{q^j}.
\]
Setting $x=\alpha^t e_v$, where $e_v$ is the $v$-th standard basis vector of $E_a^{n_0\times1}$, gives \eqref{eq:growthmatrixgeneral}. Taking all $K_a$-linear
combinations gives precisely the maps in \eqref{eq:mapgrowth}.
The identification by evaluation preceding
Lemma~\ref{lem:frobenius-coefficients} now gives the formula for the
right idealizer. By Lemma~\ref{lem:all-transports} only the
coefficient $B_0$ can be nonzero. If $\mathcal R(\C_0)=\F_q I_{n_0}$, this leaves precisely the maps $x\mapsto\lambda x$ for $\lambda\in E_a$.
The $E_a$-linear isomorphism $\eta$ intertwines these multiplications.
\end{proof}

\begin{proof}[Proof of Theorem~\ref{thm:generalgrowth}]
Lemma~\ref{lem:substituted-module} gives the rank and characteristic
of $\phi^{(a)}$. For $u\geqslant1$ let $K=\F_{q^{aM_0u}}$.
By Lemma~\ref{lem:substituted-repair-spaces} the evaluation points already
belong to $K_a$. The base change in \eqref{eq:message-base-change}
identifies $\C_{a,u}$ with the $K$-row space of $G_a$.
Proposition~\ref{prop:torsion-interpolation} gives optimality, length $an_0$, dimension
$ak_0$ over $K$, and minimum rank distance
$(\ell-s)aR_0-ab_0+1=a(d_0-1)+1$.
Here $r=ar_0$ and $\delta=a(R_0-r_0)+1=a(\delta_0-1)+1$.
The corresponding matrices have $aM_0u$ rows and $an_0$ columns. The dimension of the matrix code over $\F_q$ is
$a^2M_0k_0u$, as in \eqref{eq:generalgrowthparams}.
By \eqref{eq:generalidealizertest}, extending $K_a$ to $K$ preserves
the right idealizer. By Lemmas~\ref{lem:substituted-evaluation-action}
and~\ref{lem:all-transports}, the only possibly nonzero coefficient $B_0$ ranges
over $E_a\mathcal R(\C_0)$ inside $\Mat_{n_0}(E_a)$. Multiplication
is ordinary matrix multiplication on these coefficients. An
$\F_q$-basis of $\mathcal R(\C_0)$ remains linearly independent
over $E_a$ since the matrix obtained by listing the entries of each basis element in a row has full row rank over $\F_q$ and hence over $E_a$. Thus $\lambda\otimes B\mapsto\lambda B$ gives the algebra
isomorphism in \eqref{eq:tensor-substitution}. If $k_0<\ell r_0$,
Corollary~\ref{cor:mult-embedding} gives a field of order $q^z$
with $z\mid\gcd(M_0,n_0)$. Since $\gcd(a,z)=1$, this field and
$E_a$ are linearly disjoint over $\F_q$. Their tensor product is
the field of order $q^{az}$. The assertion for $\mathcal R(\C_0)=\F_q I_{n_0}$ follows from Lemma~\ref{lem:substituted-evaluation-action}.
\end{proof}

\section{The right idealizer at the generic point and under specialization}\label{sec:generic}

Fix the data of Theorem~\ref{thm:generic}. In particular,
$\ell\geqslant2$, $n=\ell R$, $k=sr+b$, and
$\mathfrak j=\prod_{h=1}^{\ell}\mathfrak p_h$.
At the geometric generic point we first compute the field
$\Mult(W)$ of scalars preserving the span of the evaluation
points. By Corollary~\ref{cor:mult-embedding}, this determines
the right idealizer when $k<\ell r$. We then show that the same
idealizer occurs on an open subset and count rational points
there. The final corollary combines this result with
Theorem~\ref{thm:generalgrowth}.

\subsection{Galois action on torsion and the code over the function field}
\label{subsec:function-field-code}

Let $X$ be a connected component of $X(\mathfrak a)$ as defined in
\eqref{eq:geometric-level-fiber}. Since $X$ is integral, it has a
function field $F$. Choose an algebraic closure $\overline F$ and
write $F^{\mathrm{sep}}\subseteq\overline F$ for the separable
closure of $F$ in $\overline F$. Trivialize the line bundle underlying the universal Drinfeld module at the generic point of $X$, and denote the resulting
module over $F$ by $\phi$. Let
$\pi:X(\mathfrak a\mathfrak j)\to X(\mathfrak a)$ be the morphism
of Section~\ref{subsec:moduli} that forgets the level-$\mathfrak j$ structure.

Write $\operatorname{SL}_R(\F_q)$ for the subgroup of $\GL_R(\F_q)$
consisting of matrices of determinant one.

\begin{proposition}\label{prop:torsion-monodromy}
In any ordered $\F_q$-bases of the spaces $\phi[\mathfrak p_h]$ for $1\leqslant h\leqslant\ell$, the
image of $\operatorname{Gal}(F^{\mathrm{sep}}/F)$ on their direct sum
is $\operatorname{SL}_R(\F_q)^\ell$, acting block diagonally.
The scheme $\pi^{-1}(X)$ has $(q-1)^\ell$ connected components,
each a finite \'etale Galois cover of $X$ with this group.
\end{proposition}

\begin{proof}
Set $D=\GL_R(\F_q)^\ell$ and $S=\operatorname{SL}_R(\F_q)^\ell$.
The geometric generic fiber of $\pi$ over $X$ consists of choices
$t=(b_1,\ldots,b_\ell)$ of ordered $\F_q$-bases $b_h$ of
$\phi[\mathfrak p_h]$. The group $D$ acts simply transitively
on the right by changes of basis. Fix $t$. For each
$\sigma\in\operatorname{Gal}(F^{\mathrm{sep}}/F)$ let $g_\sigma$
be the unique element of $D$ such that $t^\sigma=t\cdot g_\sigma$.
The image $H_X$ of this Galois representation is the monodromy
group.
The Galois orbit of $tg$
is $tH_Xg$ for $g\in D$, since Galois automorphisms fix the entries of $g$
(which lie in $\F_q$) and hence $(tg)^\sigma=t^\sigma g$.
These orbits correspond to the connected components of $\pi^{-1}(X)$.
Indeed, each component is integral by smoothness and maps onto $X$
because its image is nonempty, open and closed under the finite
\'etale map $\pi$. Thus the number of components above $X$ is
$[D:H_X]$, and the stabilizer in $D$ of the component corresponding
to $tH_X$ is $H_X$.

We show that $S$ fixes every component. Write $\widehat A$ for the
profinite completion of $A$ and $\mathcal K(\mathfrak l)$ for the kernel
of reduction modulo $\mathfrak l$ in $\GL_R(\widehat A)$.
Since $\mathfrak a$ and $\mathfrak j$ are coprime, reduction modulo
$\mathfrak j$ maps $\mathcal K(\mathfrak a)$ onto $D$ with kernel
$\mathcal K(\mathfrak a\mathfrak j)$. Let $\mathcal K'$ be the inverse
image of $S$ under this map. Then
\begin{equation}\label{eq:equal-level-determinants}
 \det\mathcal K'=\det\mathcal K(\mathfrak a\mathfrak j)
 =\{v\in\widehat A^\times:v\equiv1\pmod{\mathfrak a\mathfrak j}\}.
\end{equation}
Indeed, each element of $\mathcal K'$ has determinant congruent to
$1$ modulo both ideals, and every $v$ on the right occurs as the
determinant of $\operatorname{diag}(v,1,\ldots,1)$ in
$\mathcal K(\mathfrak a\mathfrak j)$.

Both subgroups are fine, since they reduce to the identity at each
prime of $\mathfrak a$. Neither imposes a condition at $\mathfrak c$.
For these levels, the change of level from
$\mathcal K(\mathfrak a\mathfrak j)$ to $\mathcal K'$ induces a finite
surjection of the geometric fibers at $\mathfrak c$ of the arithmetic
Satake compactifications \cite[Theorem~3.2(2)]{HartlYu2025}.
This map is invariant under
$\mathcal K'/\mathcal K(\mathfrak a\mathfrak j)=S$.
By \eqref{eq:equal-level-determinants} and
\cite[Theorem~1.3(5)]{HartlYu2025}, the two fibers have the same number
of connected components. The induced surjection on the sets of connected components is
therefore bijective. It follows that $S$ fixes each component of the
source. The inclusion of $X(\mathfrak a\mathfrak j)$ in this fiber
induces a bijection on components compatible with changes of basis
by Section~\ref{subsec:moduli}. Thus $S$ also fixes each component of
$X(\mathfrak a\mathfrak j)$, giving $S\subseteq H_X$.

Consequently $[D:H_X]\leqslant[D:S]=(q-1)^\ell$ for every $X$.
Since $(A/\mathfrak j)^\times$ has order $(q-1)^\ell$, the Chinese
remainder theorem and Lemma~\ref{lem:component-action} show that
$X(\mathfrak a\mathfrak j)$ has exactly $(q-1)^\ell$ times as many
connected components as $X(\mathfrak a)$.
Summing the indices over $X$ forces equality for each $X$, so
$H_X=S$. As $S$ is normal in $D$, it acts simply transitively on
the geometric generic fiber of each component of $\pi^{-1}(X)$.
This proves the assertion about the covers.
\end{proof}

The kernel $\phi[I]$ of $P_I$ lies in $F^{\mathrm{sep}}$
because $I$ is coprime to $\mathfrak c$.
The group $\operatorname{Gal}(F^{\mathrm{sep}}/F)$ permutes the
elements of $\phi[I]$, so it fixes the coefficients of the monic
separable polynomial $\prod_{x\in\phi[I]}(Z-x)$.
This polynomial represents $P_I$ by the correspondence in
Section~\ref{subsec:twisted-polynomials}.
Hence $P_I\in F\{\tau\}$. Right division in
\eqref{eq:idealaction} and \eqref{eq:fi} gives $\phi_f^I,Q_i\in F\{\tau\}$.
For each $h$, choose an ordered basis $\boldsymbol\eta_h$ of
$\phi[\mathfrak p_h]$ over $\F_q$, written as a row. Put
$\boldsymbol\beta_h=P_I(\boldsymbol\eta_h)$, where $P_I$ acts
entrywise. By Lemma~\ref{lem:localinverse}, the entries
$\beta_1^{(h)},\ldots,\beta_R^{(h)}$ form a basis of
$W_h=\phi^I[\mathfrak p_h]$.

The $F$-vector space $\Msg{F}{\phi}$ of Definition~\ref{def:message}
is independent of these bases. By \eqref{eq:message-base-change},
the map $c\otimes P\mapsto cP$ identifies
$\overline F\otimes_F\Msg{F}{\phi}$ with $\Msg{\overline F}{\phi}$.
It follows from \eqref{eq:message-dimension} over $\overline F$ that
$\dim_F\Msg{F}{\phi}=k$. Choose an
$F$-basis $P_1,\ldots,P_k$ of $\Msg{F}{\phi}$. As in \eqref{eq:theoremcode}, we define a generator matrix over $F^{\mathrm{sep}}$ by
\begin{equation}\label{eq:generic-generator}
 G\in\Mat_{k\times n}(F^{\mathrm{sep}}),\qquad
 G_{\lambda,(h,v)}=P_\lambda(\beta_v^{(h)}).
\end{equation}
The row index runs from $1$ to $k$, and the columns follow the ordered
bases for $h=1,\ldots,\ell$. By Lemma~\ref{lem:independence},
$G$ has rank $k$. Its row space over $\overline F$ is the evaluation
code $\C_{\overline F}$ of \eqref{eq:theoremcode}.

\begin{proposition}\label{prop:ffidealizer}
At the geometric generic point, let $W$ be the $\F_q$-span
of all the entries of $\bvec=(\boldsymbol\beta_1,\ldots,\boldsymbol\beta_\ell)$.
Then $\Mult(W)=\F_q$.
If $k<\ell r$, then $\mathcal R(\C_{\overline F})=\F_q I_n$.
\end{proposition}

\begin{proof}
For $\sigma\in\operatorname{Gal}(F^{\mathrm{sep}}/F)$, define
$U_{\sigma,h}\in\GL_R(\F_q)$ by
$\boldsymbol\eta_h^\sigma=\boldsymbol\eta_h U_{\sigma,h}$
for each $1\leqslant h\leqslant\ell$.
The extension $\overline F/F^{\mathrm{sep}}$ is purely inseparable,
so $\sigma$ extends uniquely to $\overline F$.

For $P=\sum_i c_i\tau^i\in F\{\tau\}$ the coefficientwise action gives
$P^\sigma=P$, since $\sigma$ fixes the $c_i$. Thus
$\sigma(P(x))=\sum_i c_i\sigma(x)^{q^i}=P(\sigma(x))$.
For a row $\boldsymbol x\in\overline F^{1\times R}$ let $P$ act
entrywise. If $U\in\Mat_R(\F_q)$, then
$P(\boldsymbol x U)=P(\boldsymbol x)U$ by $\F_q$-linearity.
Indeed, the $v$-th entry on either side is $\sum_u P(x_u)U_{uv}$.
Applying these identities first to $P_I$ yields
$\boldsymbol\beta_h^\sigma=\boldsymbol\beta_h U_{\sigma,h}$.
Applying them next to the $P_\lambda$ gives
\begin{equation}\label{eq:generic-equivariance}
 G^\sigma=G\operatorname{diag}(U_{\sigma,1},\ldots,U_{\sigma,\ell}).
\end{equation}
By Proposition~\ref{prop:torsion-monodromy}, the block matrices in
\eqref{eq:generic-equivariance} range over
$\operatorname{SL}_R(\F_q)^\ell$. Write $U$ for the block
diagonal matrix associated with $\sigma$, so that
$\bvec^\sigma=\bvec U$.

Take $\lambda\in\Mult(W)$. The field $\Mult(W)$ is finite,
so $\lambda$ belongs to $\overline{\F_q}\subseteq F$, since $F$ is
the function field of a geometric component. In particular
$\sigma(\lambda)=\lambda$. Let $B\in\Mat_n(\F_q)$ represent
multiplication by $\lambda$ in the basis $\bvec$. Applying
$\sigma$ to $\bvec B=\lambda\bvec$ gives
\[
 \bvec UB=\lambda\bvec U=\bvec BU.
\]
The entries of $\bvec$ are independent over $\F_q$, whence
$UB=BU$ for every $U\in\operatorname{SL}_R(\F_q)^\ell$.

Let $E_{ij}$ denote the matrix with a single $1$ in position
$(i,j)$ and zeros elsewhere. For distinct $i,j$ in the same
repair group we may take $U=I_n+E_{ij}$. Thus $BE_{ij}=E_{ij}B$.
Equating the entries in position $(u,v)$ gives
\[
 B_{ui}\delta_{jv}=\delta_{ui}B_{jv}.
\]
With $v=j$ this yields $B_{ui}=0$ for $u\ne i$ and
$B_{ii}=B_{jj}$. Each $i$ has such a partner $j$ because $R\geqslant2$.
Consequently $B$ is diagonal and constant on each block.
For any $i$, the identity $\lambda\beta_i=B_{ii}\beta_i$ and
$\beta_i\ne0$ give $\lambda=B_{ii}\in\F_q$. Conversely every element
of $\F_q$ preserves $W$, so $\Mult(W)=\F_q$.
If $k<\ell r$, Corollary~\ref{cor:mult-embedding} now implies that
every element of the right idealizer is a scalar matrix. All such
matrices belong to the right idealizer.
\end{proof}

\subsection{Specialization to finite fields}
\label{subsec:specialization}

Assume $k<\ell r$. Let $Y$ be a connected component of $\pi^{-1}(X)$.
Let $Z$ be the connected component of $X(\mathfrak j)$ containing $\pi_{\mathrm{rep}}(Y)$.
The components $X$, $Y$, and $Z$ fit into
\eqref{eq:level-diagram} as follows.
\begin{equation}\label{eq:component-diagram}
\begin{tikzcd}[column sep=large,row sep=scriptsize]
  & Y \arrow[d, hook] & \\
  & X(\mathfrak{aj})
    \arrow[ddl, "\pi"', near start]
    \arrow[ddr, "\pi_{\mathrm{rep}}", near start] & \\
  X \arrow[d, hook] & & Z \arrow[d, hook] \\
  X(\mathfrak a) & & X(\mathfrak j)
\end{tikzcd}
\end{equation}
The function field $F_Y$ of $Y$
is finite separable over $F$. Choose an
embedding $F_Y\hookrightarrow F^{\mathrm{sep}}\subseteq\overline F$.
At the generic point of $Y$, the full level structure supplies ordered
bases of the $\phi[\mathfrak p_h]$ over $\F_q$ with entries in $F_Y$.
Use these bases in place of the $\boldsymbol\eta_h$ in the construction
of \eqref{eq:generic-generator}, keeping the $F$-basis
$P_1,\ldots,P_k$ of $\Msg{F}{\phi}$. The resulting matrix $G_Y$ over
$F_Y$ differs from $G$ over $\overline F$ by right multiplication by
an invertible block diagonal matrix over $\F_q$. By
Proposition~\ref{prop:ffidealizer}, \eqref{eq:idealizerconjugacy} and
the invariance under field extension following
\eqref{eq:generalidealizertest}, the row space of $G_Y$ over $F_Y$
has right idealizer $\F_q I_n$.

\begin{proposition}\label{prop:coordinate-independence}
Let $y$ be a point of $Y$ or $Z$ with residue field $L$.
The code at $y$ is independent of the choice of a trivialization of the underlying line bundle at $y$. More precisely, replacing $x$ by $x'=ux$
for $u\in L^\times$ leaves the code over $L$ unchanged.
\end{proposition}
\begin{proof}
Write $x'=ux$ for a coordinate change, with $u\in L^\times$.
Put $e=R\deg I$ and $v=u^{q^e}$. In the new coordinate we have
\[
 \phi'_f=u\phi_f u^{-1},\qquad
 P'_I=vP_Iu^{-1},\qquad Q'_i=uQ_i v^{-1}.
\]
Indeed, $vP_Iu^{-1}$ is monic and separable with kernel $u\phi[I]$,
and the last identity follows by right division. The evaluation
points change from $\beta$ to $v\beta$. Since
$\tau^jQ'_i=u^{q^j}(\tau^jQ_i)v^{-1}$ and right multiplication by
$v^{-1}$ preserves $\tau$-degree, Definition~\ref{def:message} gives
$\Amb{L}{\phi'}=\Amb{L}{\phi}v^{-1}$ and
$\Msg{L}{\phi'}=\Msg{L}{\phi}v^{-1}$.
For the corresponding polynomials $P$ and $Pv^{-1}$ the identity
$(Pv^{-1})(v\beta)=P(\beta)$ proves equality of the codes.
\end{proof}

\begin{proposition}\label{prop:scalar-open}
Suppose $k<\ell r$. Let $Y$ be a connected component of
$\pi^{-1}(X)$. There is a nonempty open subset $U\subseteq Y$ such
that for every point $y\in U$, the code $\C_y$ constructed in
Section~\ref{subsec:intro-generic} from the specialized Drinfeld module
and level structure at $y$ satisfies
$\mathcal R(\C_y)=\F_q I_n$.
\end{proposition}
\begin{proof}
Choose a nonempty affine open subset $Y_0\subseteq Y$ on which the generic
coordinate extends to a trivialization of the universal line bundle.
Shrink $Y_0$ so that the coefficients of $P_I$ and the $Q_i$, as well
as the coordinates of each $P_\lambda$ in the basis
$(\tau^jQ_i)_{i,j}$ of $\Amb{F}{\phi}$, are regular. The torsion points specified by the level structure are sections of the universal line bundle. Hence the entries of $G_Y$ are regular on $Y_0$. Restrict further
to the open set where the coefficient of $\tau^0$ in $P_I$ and a
fixed generically nonzero $k\times k$ minor of $G_Y$ do not vanish.

For $y\in Y_0$, write $\phi_y$ for the specialized Drinfeld module
and $G_y$ for the matrix obtained by evaluating the entries of $G_Y$
at $y$. The identities $\phi_{f_i}=Q_iP_I$ specialize because they
hold at the generic point of the integral scheme $Y_0$.
Since $I=(f_0,f_s)$, the specialized $P_I$ has kernel contained in
$\phi_y[I]$. It is monic of $\tau$-degree $R\deg I$ and separable,
so its kernel has $q^{R\deg I}$ elements, exactly the size of
$\phi_y[I]$. Thus it is the isogeny associated with $I$ for $\phi_y$, and right
division identifies the specialized $Q_i$ with the required quotients.
By Lemma~\ref{lem:localinverse}, $P_I$ maps each basis of $\phi_y[\mathfrak p_h]$ given by the level structure to a basis of $(\phi_y)^I[\mathfrak p_h]$.

The coordinate vector of each $P_\lambda$ still lies in the kernel
of the specialization of $\Theta$ in \eqref{eq:coefficientmatrix} at $y$. Thus the rows of $G_y$
are evaluations of elements of $\Msg{\kappa(y)}{\phi_y}$, where
$\kappa(y)$ is the residue field at $y$. The chosen minor ensures
that these rows are independent. By Proposition~\ref{prop:torsion-interpolation}, the code
$\C_y$ has dimension $k$, so $G_y$ generates $\C_y$.

For each $B\in\Mat_n(\F_q)\setminus\F_q I_n$, append the rows of
$G_YB$ to $G_Y$. The resulting matrix has rank greater than $k$
over $F_Y$, since $B$ does not preserve the row space of $G_Y$.
Choose a nonzero minor of order $k+1$ for each such $B$.
Only finitely many matrices occur, since their entries lie in $\F_q$.
The coordinate ring of $Y_0$ is a domain, so the product of the
chosen minors is a nonzero regular function on $Y_0$. Let $U$ be
its nonvanishing locus. For $y\in U$ and each such $B$, the matrix
obtained by appending the rows of $G_yB$ to $G_y$ still has rank at
least $k+1$. Since $G_y$ has rank $k$, at least one row of $G_yB$
lies outside $\C_y$.
Consequently $U$ is a nonempty open subset of $Y$ on which
$\mathcal R(\C_y)=\F_q I_n$.
The nonvanishing of these minors is a condition in the residue
field of each point of $U$, so this argument applies to nonclosed
points as well.
\end{proof}

\subsection{\texorpdfstring{Rational points on the moduli scheme with full level-$\mathfrak j$ structure}{Rational points on the moduli scheme with full level structure}}
\label{subsec:rational-points}

\begin{proof}[Proof of Theorem~\ref{thm:generic}]
We first pass from the moduli scheme with full level-$\mathfrak a\mathfrak j$
structure to the one with full level-$\mathfrak j$ structure.
The action of Frobenius on the connected components of the latter
scheme gives the necessary condition $c_*\mid M$ for rationality
of the prescribed torsion over $\F_{q^M}$. When $k<\ell r$, we show
that this condition suffices for all sufficiently large $M$. Finally,
we compute a subalgebra of the right idealizer when $k=\ell r$.

\medskip
\emph{(i).}
Let $k<\ell r$ and choose $Y$ and $U$ as in
Proposition~\ref{prop:scalar-open}. The map $\pi_{\mathrm{rep}}$
of Section~\ref{subsec:moduli} forgets the level-$\mathfrak a$ structure and retains the ordered bases of the $\mathfrak p_h$-torsion spaces. It is finite, \'etale and surjective, so
$V=\pi_{\mathrm{rep}}(U)$ is a nonempty open subset of
$Z$ of \eqref{eq:component-diagram}. Every $Z$ occurs in this way, since each
component $Y$ maps onto a component of $X(\mathfrak j)$.

For $z\in V$ choose $y\in U$ above it. The relevant maps
are displayed below.
\begin{equation}\label{eq:proof-component-diagram}
\begin{tikzcd}[column sep=large,row sep=scriptsize]
  & U \arrow[d, hook] \arrow[dr, "\pi_{\mathrm{rep}}"', near start] & \\
  & Y \arrow[d, hook] & V \arrow[d, hook] \\
  X \arrow[d, hook] & X(\mathfrak{aj}) \arrow[dl, "\pi"'] \arrow[dr, "\pi_{\mathrm{rep}}"'] & Z \arrow[d, hook] \\
  X(\mathfrak a) & & X(\mathfrak j)
\end{tikzcd}
\end{equation}
Up to a change of coordinate, the Drinfeld module and the
level-$\mathfrak j$ structure at $y$ are obtained from those at
$z$ by extending scalars from $\kappa(z)$ to $\kappa(y)$.
By \eqref{eq:message-base-change} and the coordinate calculation in
Proposition~\ref{prop:coordinate-independence}, $\C_y$ is the scalar extension
of $\C_z$. The right idealizer is unchanged by
\eqref{eq:generalidealizertest}. Thus $\mathcal R(\C_z)=\F_q I_n$ for every $z\in V$, proving part~(i).

\medskip
\emph{(ii).}
Recall $d_{\mathfrak c}=\deg\mathfrak c$ and
$c_*=d_{\mathfrak c}f_{\mathrm{rep}}$ from
\eqref{eq:uniform-descent-degree}. Since $A/\mathfrak j\simeq\F_q^\ell$,
Lemma~\ref{lem:component-action} gives $N(q-1)^{\ell-1}$ connected
components of $X(\mathfrak j)$. Each orbit under the
$q^{d_{\mathfrak c}}$-power Frobenius has length $f_{\mathrm{rep}}$.
Both numbers are independent of $R$ and $\mathfrak a$.

To prove necessity, take any $1\leqslant k\leqslant\ell r$.
Suppose $\phi$ is defined over $K=\F_{q^M}$ and $W_h\subseteq K$
for all $h$. By Lemma~\ref{lem:localinverse}, the inverse of $P_I$
on $W_h$ is the restriction of a twisted polynomial over $K$.
Thus $\phi[\mathfrak p_h]\subseteq K$ for each $h$. Choosing bases
gives a $K$-point of the moduli scheme of Drinfeld modules with full level-$\mathfrak j$ structure.
The structure map embeds $\kappa(\mathfrak c)$ in $K$, so
$d_{\mathfrak c}\mid M$. The geometric component containing the
point is fixed by the $q^M$-power Frobenius. Its orbit length therefore
divides $M/d_{\mathfrak c}$, which gives $c_*\mid M$.

\medskip
\emph{(iii).}
Conversely, let $k<\ell r$ and choose a component $Z$ and a nonempty
open subset $V\subseteq Z$ from part~(i). The orbit length shows that $Z$
descends to a geometrically integral variety $Z_*$ over
$\F_{q^{c_*}}$. Write $\sigma$ for the $q^{c_*}$-power Frobenius
acting on the coefficients over $\overline{\kappa(\mathfrak c)}$.
The open subset $V$ is defined over a finite extension of $\F_{q^{c_*}}$.
Choose $e\geqslant1$ with $\sigma^e(V)=V$. The intersection
$V^\circ=\bigcap_{i=0}^{e-1}\sigma^i(V)$ is nonempty because $Z$
is irreducible. It is $\sigma$-stable and therefore descends to
an open subset $V_0\subseteq Z_*$ over $\F_{q^{c_*}}$.
Since $V^\circ\subseteq V$, a point of $V_0$ over $K=\F_{q^M}$ for
$c_*\mid M$ gives a Drinfeld module with rational $\mathfrak j$-torsion.
After choosing a coordinate over $K$, we obtain a code $\C$ with
$\mathcal R(\C)=\F_q I_n$. This construction does not require a
level-$\mathfrak a$ structure over $K$.

The geometrically integral variety $V_0$ has dimension $R-1$.
Applying Lang--Weil \cite{LangWeil1954} to the projective closure
of a nonempty affine open subset in $V_0$ and bounding the number of points
on its boundary gives a constant $C>0$ such that
\begin{equation}\label{eq:lang-weil-open}
 \#V_0(\F_{q^M})\geqslant q^{M(R-1)}(1-Cq^{-M/2}),
 \qquad c_*\mid M .
\end{equation}
Choose $M_*\geqslant\ell R$ with $q^{M_*/2}>C$. Every multiple
$M\geqslant M_*$ of $c_*$ then yields a code $\C$ with $\mathcal R(\C)=\F_q I_n$ and the parameters \eqref{eq:mainparams} of
Proposition~\ref{prop:torsion-interpolation}.
In fact $Z_*\setminus V_0$ has dimension at most $R-2$, so the
fraction of points of $Z_*(\F_{q^M})$ outside $V_0$ is $O(q^{-M})$
along these multiples, with the data and $R$ fixed.
This proves part~(iii).

\medskip
\emph{(iv).}
If $k=\ell r$, each local code has dimension $r$ by
Proposition~\ref{prop:torsion-interpolation}. The global code is contained in the product of
the local codes and has the same dimension, so it equals their product.
Its right idealizer therefore contains all matrices
$\operatorname{diag}(\lambda_1 I_R,\ldots,\lambda_\ell I_R)$ for
$\lambda_h\in\F_q$. Since $\ell\geqslant2$, this proves part~(iv).
\end{proof}

\begin{corollary}\label{cor:nondivisible-field}
Fix $A,\mathfrak c,I$ and the primes $\mathfrak p_h$ of
Theorem~\ref{thm:generic}, with $\deg I=N\nu-s>0$ and $0\leqslant s<\ell$.
Suppose $R\geqslant2$, $R\nmid c_*$, $1\leqslant b\leqslant r<R$
and $k=sr+b<\ell r$.
For infinitely many $M$ with $R\nmid M$ there exists an optimal code
with parameters \eqref{eq:mainparams} and right idealizer $\F_q I_{\ell R}$.
Infinitely many ranks $R$ admit such choices of $r,b$.
\end{corollary}

\begin{proof}
For $M=c_*(1+jR)$ with $j\geqslant1$, we have
$M\equiv c_*\not\equiv0\pmod R$. Theorem~\ref{thm:generic}(iii)
applies for all sufficiently large $j$. Since $c_*$ is independent
of $R$, every $R>\max\{2,c_*\}$ works with $r=2$ and $b=1$.
\end{proof}

Example~\ref{ex:binary-degrees} illustrates this corollary for ranks
$3$ and $8$ over $\mathbb{F}_{2}$.

\subsection{Inequivalent codes with right idealizers of distinct orders}

We can now choose codes with the smallest possible right
idealizer at several ranks. Applying Theorem~\ref{thm:generalgrowth}
with different exponents then makes the ranks equal, while the orders
of the right idealizers remain distinct.

\begin{corollary}\label{cor:many-idealizers}
Let $q$ be any prime power. Fix $A$ as in \eqref{eq:ring}, a
characteristic prime $\mathfrak c$ of degree greater than one, and
three distinct degree-one primes $\mathfrak p_1,\mathfrak p_2,\mathfrak p_3$.
Fix $I=\mathfrak p_\varpi$ coprime to
$\mathfrak c\mathfrak p_1\mathfrak p_2\mathfrak p_3$ with
$\deg I=N\nu-1>0$ for some $\nu\geqslant1$.
For every $t\geqslant1$ there exist positive integers $R,D$ with
$4\mid R$ and $R\mid D$ such that every positive multiple $M$ of $D$
admits at least $t+1$ pairwise inequivalent optimal matrix codes
over $\F_q$ with rank-locality and parameters
\begin{equation}\label{eq:many-idealizers-parameters}
 (M\times3R,3MR/4,7R/4+1,R/2,R/2+1).
\end{equation}
All arise from rank-$R$ Drinfeld modules with the prescribed
$A,\mathfrak c,I,\mathfrak p_1,\mathfrak p_2,\mathfrak p_3$.
Their right idealizers are finite fields of pairwise distinct orders.
\end{corollary}

\begin{proof}
Fix an auxiliary level as in Section~\ref{subsec:intro-generic}.
There are infinitely many primes of degree greater than one, and
only finitely many are excluded. Throughout the proof put $\ell=3$
and $s=1$. For each rank $R_i$ divisible by four, take
$r_i=R_i/2$ and $b_i=R_i/4$. Since $k_i=3R_i/4<3r_i$,
Theorem~\ref{thm:generic}(iii) supplies a code $\C_i$ over
$\F_{q^{M_i}}$ for any sufficiently large multiple $M_i$ of $c_*$,
with $\mathcal R(\C_i)=\F_q I_{3R_i}$ and
\begin{equation}\label{eq:many-seed-parameters}
 (n_i,k_i,d_i,r_i,\delta_i)
 =(3R_i,3R_i/4,7R_i/4+1,R_i/2,R_i/2+1).
\end{equation}

Start with $R_0=4$ and choose $M_0,\C_0$ as above. For the data
of Section~\ref{subsec:explicit-code}, one may take $M_0=16$ and
the code generated by \eqref{eq:seed-matrix}. For each $j=1,\ldots,t$,
choose an integer $a_j>1$ congruent to $1$ modulo
$\lcm(M_0,\ldots,M_{j-1})$. Set $R_j=a_jR_{j-1}$ and choose
$M_j,\C_j$ for this rank before proceeding to the next step.

Set $R=R_t$ and $e_i=R/R_i$ for $0\leqslant i\leqslant t$.
The integer $e_i$ is the product of the $a_j$ with $j>i$, each congruent to $1$
modulo $M_i$. Thus $e_i\equiv1\pmod{M_i}$, and
$e_0>e_1>\cdots>e_t=1$. Put $D=\lcm(R,e_0M_0,\ldots,e_tM_t)$.
For a positive multiple $M$ of $D$, apply
Theorem~\ref{thm:generalgrowth} to $\C_i$ with exponent $e_i$ and
$u=M/(e_iM_i)$. The new module has rank $e_iR_i=R$. By
\eqref{eq:generalgrowthparams} and \eqref{eq:many-seed-parameters},
its code over
$\F_{q^M}$ has length $e_in_i=3R$, dimension $e_ik_i=3R/4$ over
that field, and distance $e_i(d_i-1)+1=7R/4+1$. Its locality
parameters are $e_ir_i=R/2$ and $e_i(\delta_i-1)+1=R/2+1$.
These give \eqref{eq:many-idealizers-parameters} for all $i$.
The right idealizers have orders $q^{e_i}$, which are distinct.
Equation~\eqref{eq:idealizerconjugacy} proves the claim.
\end{proof}

The rank $R$ and the modulus $D$ may both depend on $t$.

\section{Examples over fields of characteristic two}\label{sec:example}

We illustrate two features of Theorem~\ref{thm:generic}.
The first example explains which level structure controls the
degrees of the fields of definition. We then give a generator
matrix and determine its right idealizer directly from the span
of its evaluation points.

\subsection{Binary matrix codes with \texorpdfstring{$R\nmid M$}{R not dividing M}}
\label{subsec:binary-degrees}

\begin{example}\label{ex:binary-degrees}
Let $q=2$ and let $\mathfrak j$ be the product of the primes $\mathfrak p_h$.
Each residue field is $\F_2$, so $(A/\mathfrak j)^\times=\{1\}$.
The ray class exact sequence in Section~\ref{subsec:moduli} identifies
$\operatorname{Cl}_{\mathfrak j}(A)$ with $\operatorname{Cl}(A)$.
Under the degree isomorphism with $\mathbb Z/N\mathbb Z$, the class of
$\mathfrak c$ corresponds to $d_{\mathfrak c}$ modulo $N$. Thus
$f_{\mathrm{rep}}=N/\gcd(N,d_{\mathfrak c})$ and
$c_*=\lcm(N,d_{\mathfrak c})$ by \eqref{eq:uniform-descent-degree}.

Take $\rho=T^2+T+1$, $\mathfrak c=\mathfrak p_{T^4+T+1}$ and
$I=\mathfrak p_{T^3+T+1}$. Use the three degree-one primes at
$\infty,0,1$ and put $s=1$, $\nu=2$. Then $\deg I=3=N\nu-s$,
$N=2$ and $d_{\mathfrak c}=4$, so $c_*=4$. For each of the following
choices, $k=r+b<3r$. Theorem~\ref{thm:generic}(iii) gives optimal codes
for every sufficiently large multiple $M$ of $4$.

\emph{Rank three.} Take $r=2$ and $b=1$. The parameters are
$(M\times9,3M,6,2,2)$ and the right idealizer is $\F_2 I_9$.
For $M=4(3j+1)$ with $j$ a nonnegative integer, $3$ does not divide $M$, so
$\F_{2^M}$ does not contain $\F_{2^3}$.

\emph{Rank eight.} Take $r=4$ and $b=2$. The parameters are
$(M\times24,6M,15,4,5)$ and the right idealizer is $\F_2 I_{24}$.
For $M\equiv4\pmod8$, the field $\F_{2^M}$ does not contain $\F_{2^8}$.

Thus $\F_{2^M}$ need not contain $\F_{2^R}$ in either case.
Theorem~\ref{thm:generic} does not specify how large $M$ must be.

The same data illustrate why the auxiliary level is omitted from
$c_*$. Take $\mathfrak a=\mathfrak p_{T^3+T^2+1}\mathfrak p_{T^4+T^3+1}$.
Its factors are distinct and prime to $\mathfrak c I\mathfrak j$.
The ideal $\mathfrak c$ is generated by $(T^4+T+1)/\rho^2$.
At the two factors of $\mathfrak a$ this generator reduces to $T$
and $T^3+T^2+1$, of orders $7$ and $15$, respectively. It reduces
to $1$ modulo each $\mathfrak p_h$. Since $\F_2^\times=\{1\}$, the order
of $[\mathfrak c]$ in $\operatorname{Cl}_{\mathfrak a\mathfrak j}(A)$
is $\lcm(7,15)=105$. By Lemma~\ref{lem:component-action}, the smallest field of definition of a geometric component has degree $4\cdot105=420$
over $\F_2$ at level $\mathfrak a\mathfrak j$ and degree $4$ at
level $\mathfrak j$. Only the level $\mathfrak j$ is needed for evaluation.
\end{example}

\subsection{A code from a Drinfeld module of rank four}\label{subsec:explicit-code}

Keep the ring, characteristic, auxiliary ideal and primes $\mathfrak p_h$ of
Example~\ref{ex:binary-degrees}. We now take $R=4$ and construct
a code of length $12$ and minimum rank distance $8$.
Put $T_0=1/\rho$ and $T_1=T/\rho$.
The generators $T_0,T_1$ of $A$ give the presentation
\begin{equation}\label{eq:quadraticring}
 A\simeq\F_2[Z_0,Z_1]/(Z_1^2+Z_0Z_1+Z_0^2+Z_0),
 \qquad Z_i\longmapsto T_i .
\end{equation}
Indeed, the relation reduces each polynomial to a linear combination
of $1,T_1$ over $\F_2[T_0]$. These two elements are independent over
$\F_2(T_0)$, since $T\mapsto T+1$ fixes $T_0$ and sends $T_1$ to
$T_1+T_0$.

Let $L=\F_2(z)=\F_{16}$, where $z^4+z+1=0$. In the notation of
\cite[Example~4.29]{HHY2026}, taking $\theta=z$ and the root
$\eta=z^5$ of $\rho$ gives
\begin{align}\label{eq:examplepsi}
 \Psi_{T_0}&=z^5+z^{13}\tau+z^9\tau^2,\\
 \Psi_{T_1}&=z^6+z^2\tau+z^4\tau^2. \notag
\end{align}
Multiplication in $L\{\tau\}$ verifies that these polynomials commute
and satisfy \eqref{eq:quadraticring}. They define a rank-one Drinfeld
module. To check its rank, write a nonconstant $f\in A$ as
$f=c+\sum_{i=1}^d T_0^{i-1}(a_iT_0+b_iT_1)$ with
$c,a_i,b_i\in\F_2$ and $(a_d,b_d)\ne(0,0)$.
The last summand has pole order $d$ at $P_\rho$ since
$\rho\nmid a_d+b_dT$. Its image has $\tau$-degree $2d$ since
$a_dz^9+b_dz^4\ne0$. All preceding terms have smaller pole order
and smaller $\tau$-degree. Thus $\deg_\tau\Psi_f=2d=\deg_A(f)$.

Define $\phi_f=\Psi_{f^4}=\Psi_f^{\circ4}$, where the last expression
denotes fourfold composition. Precomposition with $f\mapsto f^4$
on $A$ gives $\deg_\tau\phi_f=4\deg_A(f)$ for every $f\ne0$.
The structure map of $\phi$ is evaluation at $T=z^4$, as one sees
from the constant coefficients in \eqref{eq:examplepsi}. Hence
$\mathfrak c=\mathfrak p_{T^4+T+1}$.
Here the fourth power acts on $A$. In
Theorem~\ref{thm:generalgrowth} we replace $\tau$ by $\tau^a$ in the twisted polynomials $\phi_f$.

The primes corresponding to $\infty,0,1$, respectively, are
$\mathfrak p_1=\pinf=(T_0,T_1)$,
$\mathfrak p_2=\mathfrak p_T=(T_0+1,T_1)$ and
$\mathfrak p_3=\mathfrak p_{T-1}=(T_0+1,T_1+1)$.
With $s=1$, $\nu=2$ and $\varpi=T^3+T+1$, equation
\eqref{eq:primeideal} gives $I=(f_0,f_1)$, where
$f_0=\varpi/\rho^2=T_0+T_1+T_0T_1$ and
$f_1=T\varpi/\rho^2=1+T_0^2+T_0T_1$.
The monic greatest common right divisor $P_I$ of
$\phi_{f_0},\phi_{f_1}$ has $\tau$-degree $12$. Right division
$\phi_{f_i}=Q_iP_I$ gives
\begin{align}\label{eq:exampleQ}
 Q_0&=z^5+z^3\tau+z^4\tau^2+z^{10}\tau^4,\\
 Q_1&=z^9+z^5\tau+z\tau^2+z^8\tau^3+z^5\tau^4. \notag
\end{align}

Write $K_0=\F_{2^{16}}=\F_2(w)$, where
$w^{16}+w^{12}+w^3+w+1=0$. Embed $L$ in $K_0$ by sending
$z$ to $w+w^3+w^4$.
In the lists of basis elements and the generator matrix, the integer
$\sum_{t=0}^{15}a_t2^t$ denotes $\sum_{t=0}^{15}a_tw^t\in K_0$
for $a_t\in\{0,1\}$. For instance, $26$ denotes the image of $z$.
Compute $\phi^I_{T_i}$ by right division of $P_I\phi_{T_i}$ by $P_I$
for $i=0,1$. For each $h$, the two generators of $\mathfrak p_h$
give two linear equations over $\F_2$ for $x\in K_0$ with values in
$K_0$. Their common kernels $W_h=\phi^I[\mathfrak p_h]$ have the
ordered bases
\[
 \begin{array}{c|rrrr}
 h & \beta_1^{(h)}&\beta_2^{(h)}&\beta_3^{(h)}&\beta_4^{(h)}\\
 \hline
 1&324&7400&17998&42692\\
 2&3185&4248&26023&41369\\
 3&2742&5889&8539&18071
 \end{array}.
\]
Each row consists of four independent solutions, which suffices
because $\dim_{\F_2}W_h=4$. The orders of $x\mapsto x^{16}$ on these
three spaces are $2,4,4$, respectively, as can be checked on the
displayed bases. Thus $K_0$ is the smallest extension of $L$ containing
all three spaces by Proposition~\ref{prop:splitting}.

For $r=2$ and $b=1$, the polynomials $Q_0,Q_1$ already satisfy the
degree bound in Definition~\ref{def:message}. For $x,y\in K_0$ the
combination $x\tau Q_0+y\tau Q_1$ lies in $\Msg{K_0}{\phi}$ precisely
when its coefficient of $\tau^5$ vanishes. Thus the matrix
$\Theta$ in \eqref{eq:coefficientmatrix} imposes one equation,
$z^5x+z^{10}y=0$. Taking $(x,y)=(1,z^{10})$ gives the basis
$Q_0,Q_1,P_3$ of $\Msg{K_0}{\phi}$. Here
$P_3=\tau Q_0+z^{10}\tau Q_1$ simplifies to
$z^9(\tau+\tau^2+\tau^3)+z^{11}\tau^4$.
Evaluating this basis on the ordered bases of $W_1,W_2,W_3$ gives
\begin{equation}\label{eq:seed-matrix}
\begingroup\setlength{\arraycolsep}{1.8pt}
G=\left(\begin{array}{rrrr|rrrr|rrrr}
0 & 0 & 0 & 0 & 20 & 7398 & 10680 & 18394 & 20490 & 19705 & 9499 & 61513\\
7607 & 7597 & 2743 & 63316 & 0 & 0 & 0 & 0 & 20490 & 19705 & 9499 & 61513\\
27 & 7596 & 63183 & 64829 & 272 & 7672 & 31051 & 47715 & 63376 & 63371 & 18287 & 59036
\end{array}\right).
\endgroup
\end{equation}
Let $\C_0$ be the row space of $G$ over $K_0$. Proposition~\ref{prop:torsion-interpolation}
gives the parameters of the corresponding binary matrix code as $(16\times12,48,8,2,3)$. One can read off the
minimum rank distance directly. A nonzero polynomial in $\Msg{K_0}{\phi}$ has
$\tau$-degree at most four, so its kernel on the $12$-dimensional
$\F_2$-span of the evaluation points has dimension at most four. The first row of $G$ is
nonzero with four initial zeros, so its rank weight is exactly eight.

\begin{proposition}\label{prop:computedidealizer}
The code $\C_0$ generated by \eqref{eq:seed-matrix} satisfies
$\mathcal R(\C_0)=\F_2 I_{12}$.
\end{proposition}

\begin{proof}
Let $W$ be the $\F_2$-span of the twelve evaluation points.
We use $\xi_j$ for the element of $K_0$ represented by the integer
$j$ in the basis $1,w,\ldots,w^{15}$. Put $\omega=z^5=\xi_{350}$.
The relation $z^4=z+1$ gives $\omega^2+\omega+1=0$, so
$\F_2(\omega)=\F_4$. Multiplying $\xi_{3185}$ by $\omega$ and
reducing modulo $w^{16}+w^{12}+w^3+w+1$ gives $\xi_{4247}$.

To see that this product lies outside $W$, consider the linear
functional
\[
 \sum_{i=0}^{15}a_iw^i\longmapsto a_3+a_4+a_6+a_7+a_8+a_{12}.
\]
Reading the indicated bits of each of the twelve displayed integers
gives zero in every case. The same sum for $4247$ is one.
Thus $\omega W\not\subseteq W$ since $\xi_{3185}\in W$.
Both $W$ and $K_0$ are vector spaces over $\Mult(W)$, so
$[\Mult(W):\F_2]$ divides $\gcd(12,16)=4$. An extension of
degree two or four inside $K_0$ contains $\F_4$, which we have
excluded. Hence $\Mult(W)=\F_2$. Since $k=3<6=\ell r$,
Corollary~\ref{cor:mult-embedding} gives the assertion.
\end{proof}

The supplementary material provides a second verification by
exhibiting a nonsingular minor of order $143$ in the linear system
$GBH=0$. With $R_0=4$ and $M_0=16$, this code gives an explicit
initial choice for Corollary~\ref{cor:many-idealizers} over $\F_2$.
For each positive integer $a\equiv1\pmod {16}$,
Theorem~\ref{thm:generalgrowth} gives a code over $\F_{2^{16a}}$
whose right idealizer is isomorphic to $\F_{2^a}$. We next count classes even when the right idealizer
is fixed.

\section{Counting equivalence classes of matrix codes}\label{sec:count}

In this section all the data of Theorem~\ref{thm:generic} are fixed
and $k<\ell r$. Write $\Omega=\overline{\kappa(\mathfrak c)}$.
By Proposition~\ref{prop:matrix-recovery}, we can obtain a lower
bound by counting the points $[\beta_1:\cdots:\beta_n]$ of
$\PP^{n-1}(\F_{q^M})$ determined by the ordered evaluation points.
We first show that the corresponding morphism to projective space
is nonconstant on every integral curve in its domain.

\subsection{When torsion points determine a constant Drinfeld module}

\begin{lemma}\label{lem:constant-torsion}
Let $F$ be the function field of an integral curve over $\Omega$,
and let $\psi$ be a rank-$R$ Drinfeld $A$-module over $F$ of
characteristic $\mathfrak c$. If
$\psi[\mathfrak p]\subseteq\Omega$ for one degree-one prime
$\mathfrak p\ne\mathfrak c$, then all coefficients of all $\psi_a$, $a\in A$,
lie in $\Omega$.
\end{lemma}
\begin{proof}
Write $\psi_{T_i}=\sum_j c_{ij}\tau^j$ for $0\leqslant i<N$.
The coefficients $c_{i0}$ belong to $\Omega$ because the structure
map factors through the finite field $\kappa(\mathfrak c)$.
Suppose some coefficient has a pole at a place $v$ of the smooth
projective model of $F$. Put
\[
 h=\min_{\substack{0\leqslant i<N,\ j\geqslant1\\c_{ij}\ne0}}
       \frac{v(c_{ij})}{q^j-1}<0.
\]
Extend $v$ to an algebraic closure, retaining its normalization on $F$,
and choose $\alpha$ in a finite extension with $v(\alpha)=h$.
In $\psi'=\alpha\psi\alpha^{-1}$ the new coefficient of $\tau^j$
has valuation $v(c_{ij})-(q^j-1)h$. Thus all the generators have
integral coefficients and the coefficient of $\tau^j$ in at least one generator is a unit for some $j>0$. Reduction defines an injective map
$A\to\Omega\{\tau\}$. Indeed a nonzero kernel would give a finite
image, whereas the powers of an element of positive $\tau$-degree have
distinct degrees.

Choose $m\geqslant1$ with $\mathfrak p^m=(g)$, possible since
$\operatorname{Cl}(A)$ is finite. The reduction of $\psi'_g$ has
positive $\tau$-degree. Otherwise it would belong to $\Omega$ and
be algebraic over $\F_q$, contrary to injectivity and the
transcendence of $g$ over $\F_q$. On the other hand,
$\psi'[\mathfrak p]=\alpha\psi[\mathfrak p]$, so every nonzero
$\mathfrak p$-torsion point has valuation $h<0$.

If $x$ were a nonzero integral root of $\psi'_g$, take the least
$i\geqslant1$ such that $\mathfrak p^i$ annihilates $x$.
Some $b\in\mathfrak p^{i-1}$ would satisfy $\psi'_b(x)\ne0$.
This point would be integral, since the $T_i$ generate $A$, and
annihilated by $\mathfrak p$, a contradiction. Thus every nonzero
root of $\psi'_g$ has negative valuation. As
$\mathfrak p\ne\mathfrak c$, the coefficient $\gamma(g)$ of $\tau^0$
is a nonzero constant. Separability gives
\[
 \psi'_g(X)=\gamma(g)X
   \prod_{0\ne x\in\ker\psi'_g}(1-X/x).
\]
This reduces to $\gamma(g)X$, contradicting positive $\tau$-degree.
Hence no coefficient has a pole, and a regular function on the
projective curve is constant. This proves the assertion for the
generators and therefore for every $a\in A$.
\end{proof}

\subsection{The morphism to projective space defined by the evaluation points}

Choose an ordered $\F_q$-basis in each summand corresponding to
$\mathfrak p_h$ in the source of the full level-$\mathfrak j$
structure. On a component $Z$ of $X(\mathfrak j)$, write
$\eta_1,\ldots,\eta_n$ for the images of the basis vectors in a
local coordinate. On a nonempty open subset $Z^0$ of $Z$, define
\begin{equation}\label{eq:tuple-map}
 \Phi:Z^0\longrightarrow\PP^{n-1}_\Omega,\qquad
 y\longmapsto [P_I(\eta_1):\cdots:P_I(\eta_n)] .
\end{equation}
To construct $Z^0$, trivialize the universal line bundle on a
nonempty open subset. Shrink this subset so that the coefficients
of $P_I$ and of the quotients for $f_0,f_s$ at the generic point
are regular there and the constant coefficient of $P_I$ is nowhere
zero. The specialization
argument in Proposition~\ref{prop:scalar-open} identifies this $P_I$
at every point, since $I=(f_0,f_s)$. Lemma~\ref{lem:localinverse}
shows that each homogeneous coordinate in \eqref{eq:tuple-map} is nonzero. By the coordinate change
in Proposition~\ref{prop:coordinate-independence}, another
trivialization multiplies them by the same scalar.

\begin{proposition}\label{prop:finite-tuple}
After shrinking $Z^0$ to a nonempty open subset, the geometric fibers of
$\Phi$ have uniformly bounded cardinality.
\end{proposition}
\begin{proof}
Suppose a fiber over a closed point has positive dimension. It
contains an integral curve. Work over its function field $F$ and
let $P:\phi\to\psi=\phi^I$ be the isogeny associated with $I$.
Since $\Phi$ is constant along the curve, each ratio
$P(\eta_i)/P(\eta_1)$ belongs to $\Omega$. Choose a coordinate on
the target such that $P(\eta_1)=1$. Then all the $P(\eta_i)$ belong
to $\Omega$. In particular, $\psi[\mathfrak p_1]\subseteq\Omega$
by Lemma~\ref{lem:localinverse}. Lemma~\ref{lem:constant-torsion}
now shows that $\psi$ is defined over $\Omega$ in this coordinate.

To recover the source, take $f\in I\setminus\mathfrak c$.
In the new coordinates we have
\[
 \phi_f=QP,\qquad PQ=\psi_f,\qquad Q\psi_a=\phi_aQ\quad(a\in A).
\]
The first identity is \eqref{eq:quotient} after the coordinate
change. The other two follow by right cancellation of $P$.
Scale the source coordinate to make $Q$ monic, replacing $P$
accordingly. Since $\psi_f$ is separable, so is $Q$, and
$\ker Q\subseteq\ker\psi_f\subseteq\Omega$. The monic polynomial
$Q(X)$ is the product of $X-x$ over its roots, hence has constant
coefficients. Right division of $Q\psi_a$ by $Q$ now gives
$\phi_a\in\Omega\{\tau\}$. The torsion points specified by the level structure also lie in $\Omega$, since they are roots of nonzero polynomials over $\Omega$. Thus the generic point of the curve represents the
base change of a single $\Omega$-valued point of the fine moduli
scheme. This contradicts the inclusion of the curve in $Z^0$.

Let $T$ be the reduced closure of the image of $\Phi$. Both $Z^0$
and $T$ are integral varieties over $\Omega$, and the induced
morphism $Z^0\to T$ is dominant. Its generic fiber has dimension
$\dim Z^0-\dim T$ by the fiber dimension theorem. If this difference
were positive, there would be a nonempty open subset of $T$ over
which all fibers were nonempty and of positive dimension. Such an
open subset contains a closed point because $T$ is of finite type
over the algebraically closed field $\Omega$. This contradicts the
preceding argument. Hence $\Omega(Z)$ has transcendence degree zero
over $\Omega(T)$. The extension is finitely generated and therefore
finite.

Choose a nonempty affine open subset $\operatorname{Spec} B$ of $T$
and a nonempty affine open subset $\operatorname{Spec} C$ of its
inverse image in $Z^0$. Dominance and integrality give an inclusion
$B\subseteq C$, and $C$ is a finitely generated $B$-algebra.
Each of a finite set of algebra generators of $C$ satisfies a monic
equation over $\operatorname{Frac}(B)$. Choose $b\in B\setminus\{0\}$
clearing the denominators of the coefficients of all these equations.
Then $C[1/b]$ is integral and of finite type over $B[1/b]$, hence
finite as a module. If $B_0$ elements generate this module, then
after base change to the algebraically closed residue field of any
geometric point of $\operatorname{Spec}B[1/b]$ the resulting algebra
has vector space dimension at most $B_0$. Each of its distinct
maximal ideals contributes at least one to this dimension by the
Chinese remainder theorem. Thus the restriction of $\Phi$ to the
nonempty open subset $\operatorname{Spec}C[1/b]$ has at most $B_0$
points in every geometric fiber. This argument applies also when
the function field extension is inseparable.
\end{proof}

\subsection{Comparison with projective interpolation}\label{sec:projective}

Proposition~\ref{prop:torsion-interpolation} shows that our construction
and Chen's linearized interpolation give the same code when the
evaluation points agree. Here we compare the codes obtained from
torsion points with those obtained from the subspaces used in
Chen's method of projective interpolation
\cite[Section~4]{ChenInterpolation2026}. Take $K=\F_{q^M}$, $n=\ell R$, $\ell\geqslant2$,
$M>n$, and $k<\ell r$. We allow any positive divisor $e$ of
$\gcd(M,R)$ for which $\ell\leqslant q^e+1$. The proof of
\cite[Theorem~4.2]{ChenInterpolation2026} takes $e=\gcd(M,R)$.
Allowing the other divisors makes the role of the subfield in
the right idealizer explicit.

Put $E=\F_{q^e}$ and $B=R/e$. Choose $\theta$ with $K=E(\theta)$
and set $V_i=\{f(\theta):f\in E[Z],\ \deg f<i\}$, with $V_0=0$.
Choose a subset $\Lambda\subseteq E$ of cardinality $\ell-1$ and define
\begin{equation}\label{eq:projective-spaces}
 U_c=(\theta^B-c)^{-1}V_B\quad(c\in\Lambda),\qquad
 U_\infty=V_B .
\end{equation}
Let $A_0$ be the monic $q^e$-linearized subspace polynomial of
$V_{sB}$. To see its linearity, start with $X$ for the zero
space and replace the polynomial $A$ for a space $V$ by
$A(X)^{q^e}-A(v)^{q^e-1}A(X)$ when adjoining $Ev$ with $v\notin V$.
The new polynomial is monic with root space $V+Ev$.
Define $B_i(X)=A_0(\theta^{iB}X)$, $0\leqslant i\leqslant s$.
Concatenate ordered $\F_q$-bases of the spaces in
\eqref{eq:projective-spaces} and evaluate the following space
of linearized polynomials on the resulting list of points.
\begin{equation}\label{eq:projective-message}
 \Span_K\{\tau^jB_i:0\leqslant j<r,\ 0\leqslant i\leqslant s\}
 \ \cap\ \{P:\degq P\leqslant sR+b-1\}.
\end{equation}

\begin{proposition}\label{prop:projective-idealizer}
The code obtained by evaluating the polynomials in
\eqref{eq:projective-message} on these bases has parameters
\eqref{eq:mainparams}. Its vector of evaluation points satisfies
\eqref{eq:recover-line}.
Its right idealizer consists exactly of the matrices representing
multiplication by elements of $E$.
\end{proposition}
\begin{proof}
Write $\Delta=\prod_{c\in\Lambda}(\theta^B-c)$. We first verify the direct sum decomposition and the identities
on each summand used in \cite[proof of Theorem~4.2]{ChenInterpolation2026}
for the divisors $e$ considered here. The $\F_q$-span of all the
evaluation points is
\begin{equation}\label{eq:projective-sum}
 W_{\mathrm{pr}}=
 U_\infty\oplus\bigoplus_{c\in\Lambda}U_c
 =\Delta^{-1}V_{\ell B}.
\end{equation}
Indeed multiplying by $\Delta$ sends the sum into $V_{\ell B}$.
A relation becomes a polynomial of degree at most $\ell B-1$
vanishing at $\theta$, hence a polynomial identity since
$[K:E]=M/e>\ell B$. Reduction modulo each $Z^B-c$ kills every
term except the one with that denominator, whose numerator must
therefore vanish. The term at infinity then vanishes as well.
This proves directness, and dimension gives the equality.

All $B_i$ have $\tau$-degree $sR$. For $x\in U_c$ and $1\leqslant i\leqslant s$,
$(\theta^{iB}-c^i)x$ belongs to $V_{iB}$ by factoring the difference
of powers. Thus $B_i(x)=c^iB_0(x)$. Also $U_c\cap V_{sB}=0$.
Indeed, clearing the denominator would otherwise give
$f(Z)=(Z^B-c)g(Z)$ with $\deg f<B$, $\deg g<sB$, and $f\ne0$,
since both sides have degree less than $[K:E]$. Thus $B_0$ is
injective on $U_c$. On $U_\infty$ the maps $B_i$ with $i<s$ vanish, and $B_s$ is injective by independence of the powers of $\theta$
of degrees $0,\ldots,(s+1)B-1$.

Consider a $K$-linear relation among the evaluations of
$\tau^j B_i$ for $0\leqslant j<R$ and $0\leqslant i\leqslant s$.
On $U_c$, substitute $B_i(x)=c^i B_0(x)$. The resulting
linearized polynomial in $B_0(x)$ has $\tau$-degree at most $R-1$
and vanishes on the $R$-dimensional $\F_q$-space $B_0(U_c)$.
It is zero by Lemma~\ref{lem:root-dimension}. The same argument
on $U_\infty$ uses $B_s(U_\infty)$. Thus for each $j$ the coefficients
of the relation satisfy a homogeneous system with rows
$(1,c,\ldots,c^s)^{[j]}$ for $c\in\Lambda$ and $(0,\ldots,0,1)$.
These rows have rank $s+1$ by interpolation, which proves linear
independence.

We now impose the degree bound in \eqref{eq:projective-message}.
For each $b\leqslant j<r$ the polynomial $\tau^j B_0$ has
$\tau$-degree exactly $sR+j$. Its leading coefficient is nonzero.
In decreasing order of $j$, the vanishing of the coefficients
of $\tau^{sR+j}$ determines the coefficients of these $r-b$
polynomials uniquely in terms of the other coefficients. Thus the
dimension is $(s+1)r-(r-b)=k$, and evaluation is injective by the
independence just proved.

On the summand $U_c$ each word is the evaluation of a linearized
polynomial of $\tau$-degree at most $r-1$ on the image under $B_0$
of the chosen basis. At infinity the same statement holds with
$B_s$. Each image consists of $R$ independent elements over
$\F_q$. By Lemma~\ref{lem:root-dimension}, each nonzero local
word has rank at least $R-r+1=\delta$. On the whole space
$W_{\mathrm{pr}}$, a nonzero polynomial in
\eqref{eq:projective-message} has a kernel of dimension at most
$sR+b-1$. Its word therefore has rank at least $(\ell-s)R-b+1$.
The upper bound \eqref{eq:bound} gives equality.
The $B_i$ have common $\tau$-degree $sR$, and the evaluations of
the $\tau^j B_i$ for $0\leqslant j<R$ are independent. By the
observation following Proposition~\ref{prop:recovery}, its proof
applies with $B_i$ in place of $Q_i$. This proves \eqref{eq:recover-line}
and gives the embedding of the right idealizer into
$\Mult(W_{\mathrm{pr}})$ in \eqref{eq:mult-embedding}.

By \eqref{eq:projective-sum}, $\Mult(W_{\mathrm{pr}})=\Mult(V_{\ell B})$.
If $\lambda\in\Mult(V_{\ell B})$, then $\lambda\in V_{\ell B}$ since $1\in V_{\ell B}$.
If $\lambda=f(\theta)$ with $f\in E[Z]$ and $0<v=\deg f<\ell B$, then
$\lambda\theta^{\ell B-v}$ has degree $\ell B<[K:E]$ and lies
outside $V_{\ell B}$. This is impossible, so $\lambda\in E$.
Conversely each $B_i$ is $E$-linear. For $\lambda\in E^\times$
the substitution $X\mapsto\lambda X$ multiplies each generator
$\tau^jB_i$ by $\lambda^{q^j}$ and preserves the degree of every
nonzero polynomial in \eqref{eq:projective-message}. The matrices
representing multiplication by elements of $E$ on $W_{\mathrm{pr}}$
therefore belong to the right idealizer. This proves equality.
\end{proof}

\subsection{Spans of the evaluation points on a geometric component}

When $e=1$, the right idealizer in
Proposition~\ref{prop:projective-idealizer} is $\F_q I_n$.
To distinguish the codes in this case, we use
\eqref{eq:projective-sum}. It shows that $W_{\mathrm{pr}}$
has a basis over $\F_q$ of the form
$y_0,y_0\theta,\ldots,y_0\theta^{n-1}$, where $y_0\ne0$.
The existence of such a basis is preserved by multiplication of
the subspace by a nonzero scalar and by Frobenius conjugation.

\begin{lemma}\label{lem:avoid}
Under the assumptions of Theorem~\ref{thm:classes}, every component
of $X(\mathfrak j)$ has a nonempty open subset on which
$\Mult(W)=\F_q$ and $W$ has no $\F_q$-basis of the form $(y_0\theta^i)_{i=0}^{n-1}$.
\end{lemma}
\begin{proof}
Fix a component $Z$ and a component $Y$ above it as in
\eqref{eq:component-diagram}. We may test the two properties at
the geometric generic point using the coordinates of
Section~\ref{subsec:function-field-code}. Both properties are
invariant under multiplying $W$ by a nonzero scalar or changing
its $\F_q$-basis, and they are unchanged by extending the ambient
field. Indeed, if $\lambda\in\Mult(W)$, then $\lambda=(\lambda x)/x$ for any nonzero $x\in W$. Likewise, for a basis of the indicated form we have $\theta=y_1/y_0$. By
Proposition~\ref{prop:ffidealizer}, the first assertion holds at that point.

Suppose there is a basis $y_i=y_0\theta^i$ for $0\leqslant i<n$.
The field generated over $\F_q$ by all ratios $x/y$ with $x,y\in W$,
$y\ne0$, is exactly $\F_q(\theta)$. The group
$S=\operatorname{SL}_R(\F_q)^\ell$ acts faithfully on $W$ by
Proposition~\ref{prop:torsion-monodromy} and the equivariance of $P_I$.
Its action on $\F_q(\theta)$ is well defined, since two Galois
elements acting alike on $W$ agree on every ratio. An element in
the kernel acts on $W$ by multiplication by the single scalar
$\sigma(y_0)/y_0$, which belongs to $\F_q^\times$. Thus the kernel
has order at most $q-1$. If $\theta$ is algebraic over $\F_q$, then
the action on $\F_q(\theta)$ is trivial because the geometric Galois
group fixes $\Omega$. If $\theta$ is transcendental, the image has
order at most $|\operatorname{PGL}_2(\F_q)|=q(q^2-1)$. Indeed
an invertible rational substitution has degree one, by multiplicativity
of degrees under composition. Both cases contradict
\[
 \frac{|S|}{q-1}\ \geqslant\ \frac{[q(q^2-1)]^2}{q-1}
       \ >\ q(q^2-1),
\]
since each factor contains $\operatorname{SL}_2(\F_q)$ and $\ell\geqslant2$.

On $Z^0$ in \eqref{eq:tuple-map}, the condition
$\Mult(W)\ne\F_q$ holds exactly when $\bvec B$ is proportional to
$\bvec$ for some nonscalar $B\in\Mat_n(\F_q)$. This defines a
finite union of closed subsets.
For each $V\in\GL_n(\F_q)$, put $(y_0,\ldots,y_{n-1})=\bvec V$.
The equations $y_0y_{i+1}=y_1y_i$ for $1\leqslant i\leqslant n-2$
define a closed subset. Since $y_0\ne0$, they hold exactly when $y_i=y_0(y_1/y_0)^i$ for all $i$. There are only finitely many $V$. Removing both
closed subsets leaves a nonempty open subset of $Z^0$.
\end{proof}

\subsection{Counting Frobenius orbits}

We will count orbits first on the full moduli scheme and then on a
closed subset that contains every point giving an exceptional class.
We record the estimate for both applications.

\begin{lemma}\label{lem:orbit-estimate}
Let $Y$ be a scheme of finite type over $\F_{q^a}$ of dimension at
most $t$, where $a\geqslant1$ and $t\geqslant0$ are fixed integers.
For $a\mid M$, let $o_Y(M)$ be the number of orbits of the
$q^a$-power Frobenius on $Y(\F_{q^M})$. Then
\[
 o_Y(M)=
 \begin{cases}
 O(1),&t=0,\\
 O(q^{Mt}/M),&t\geqslant1.
 \end{cases}
\]
The implied constants are independent of $M$.
\end{lemma}

\begin{proof}
We may replace $Y$ by its reduction, since this does not change
its points over any field. Cover the reduction by finitely many
affine open subsets and consider the irreducible components of
these affine subsets over $\F_{q^a}$. For each component of
dimension $u$, Noether normalization gives a finite morphism to
$\mathbb A^u_{\F_{q^a}}$. A fixed number of module generators of
its coordinate ring over the polynomial ring bounds the number of
geometric points in every fiber. Summing over this finite collection
gives a constant $C_Y$ such that
\[
 \#Y(\F_{q^m})\leqslant C_Y q^{mt}
 \qquad\text{for every positive multiple $m$ of $a$}.
\]
For $t=0$ this bounds the number of orbits as well.

Suppose $t\geqslant1$. The $q^a$-power Frobenius generates the
Galois group of $\F_{q^M}$ over $\F_{q^a}$, of order $M/a$.
The number of orbits of length $M/a$ is at most
$a C_Y q^{Mt}/M$. If a point has orbit length $h<M/a$, then
$h\mid M/a$ and the $q^{ah}$-power Frobenius fixes the point.
It is therefore defined over $\F_{q^{ah}}$. The integer $m=ah$
is a proper divisor of $M$, so $m\leqslant M/2$. The number of
points lying in shorter orbits is at most
\[
 \sum_{\substack{m\mid M,\ m<M\\a\mid m}}
       \#Y(\F_{q^m})
 \leqslant C_Y M q^{Mt/2}.
\]
This quantity is $o(q^{Mt}/M)$, since $M^2 q^{-Mt/2}$ tends to
zero. Each shorter orbit contains at least one such point.
Adding the two estimates proves the lemma.
\end{proof}

\begin{proof}[Proof of Theorem~\ref{thm:classes}]
The vanishing assertion follows from Theorem~\ref{thm:generic}(ii).
In the rest of the proof let $M$ run through multiples of $c_*$,
put $K=\F_{q^M}$, and write $d=R-1$ and $\kappa=\kappa(\mathfrak c)$.
We use the fiber
\[
 \mathcal X=\mathcal Y^R(\mathfrak j)
   \times_{\operatorname{Spec}A[1/\mathfrak j]}
           \operatorname{Spec}\kappa
\]
of the moduli scheme with full level-$\mathfrak j$ structure.
Its base change to $\Omega$ is $X(\mathfrak j)$, and each geometric
component has dimension $d$.

\medskip
\emph{From rational points to equivalence classes.}
All embeddings of $\kappa$ into $K$ in this proof fix $\F_q$.
Since $d_{\mathfrak c}\mid M$, the image of each embedding is the
unique subfield of $K$ of order $q^{d_{\mathfrak c}}$, and there
are precisely $d_{\mathfrak c}$ such embeddings. Fix one of them.
A point of $\mathcal X(K)$
gives a Drinfeld module with an ordered basis for each of the
$\mathfrak p_h$-torsion spaces. Applying $P_I$ gives the bases
used in \eqref{eq:theoremcode}. A change of coordinate on the
underlying line leaves the code unchanged by
Proposition~\ref{prop:coordinate-independence}. A change of the
ordered bases acts by an invertible block diagonal matrix over
$\F_q$ on the right, so it preserves the equivalence class.
Conversely, for any module counted for this embedding, each $W_h$
is contained in $K$. The inverse of $P_I$ on $W_h$ is defined
over $K$ by Lemma~\ref{lem:localinverse}. Thus every
$\phi[\mathfrak p_h]$ is rational over $K$. Choosing bases produces
a full level-$\mathfrak j$ structure over $K$ and hence a point of
$\mathcal X(K)$ giving the required class.

Let $\sigma$ be the $q^{d_{\mathfrak c}}$-power Frobenius, where
$d_{\mathfrak c}=[\kappa:\F_q]$. The construction commutes with
$\sigma$. Indeed, conjugating the coefficients in the left ideal of
Definition~\ref{def:idealisogeny} carries its monic generator to the
monic generator for the conjugate module. Uniqueness of right division
then gives the conjugate quotients, and the degree constraints on
their linear combinations are preserved. Conjugating the ordered
torsion bases consequently conjugates each codeword entrywise.
This is an invertible $\F_q$-linear transformation applied to
every column in the matrix representation. Points of a single
$\sigma$-orbit therefore give a single equivalence class.

\medskip
\emph{Upper bound in part~(i).}
Since $d\geqslant1$, Lemma~\ref{lem:orbit-estimate} with
$a=d_{\mathfrak c}$ and $t=d$ gives
$o_{\mathcal X}(M)=O(q^{Md}/M)$. The preceding argument gives
a surjection from these orbits to the classes arising for the
chosen embedding. Summing over the $d_{\mathfrak c}$ embeddings
may count some classes more than once and gives the upper bound
$\Nall(M)=O(q^{Md}/M)$.

\medskip
\emph{Lower bound in part~(i).}
Fix one embedding and a geometric component $Z$ of $X(\mathfrak j)$.
On $Z$ intersect the nonempty open subset in
Proposition~\ref{prop:finite-tuple} with the nonempty open subset in
Theorem~\ref{thm:generic}(i). Their intersection is nonempty by
irreducibility. By Lemma~\ref{lem:component-action}, $Z$ is fixed
by the $q^{c_*}$-power Frobenius. Intersect the open subset just
obtained with all its conjugates under this Frobenius. As in the
proof of Theorem~\ref{thm:generic}(iii), there are only finitely
many such conjugates, and their intersection descends to a nonempty
geometrically integral open subset $V$ over $\F_{q^{c_*}}$.
The choice of $V$ is independent of $M$. Its dimension is $d$.
Applying the Lang--Weil estimate as in \eqref{eq:lang-weil-open}
gives $\#V(K)\geqslant q^{Md}/2$ for all sufficiently large $M$
in the prescribed sequence.

For $y\in V(K)$, choose a coordinate on the underlying line over
$K$. Computing $P_I$ by right division over $K$ shows that the
evaluation points in this coordinate belong to $K$. Any other
coordinate over $\Omega$ multiplies them all by the same nonzero
scalar by Proposition~\ref{prop:coordinate-independence}.
The projective point $\Phi(y)$ of \eqref{eq:tuple-map} thus lies in
$\PP^{n-1}(K)$, even if the trivialization used to define $\Phi$
was chosen over $\Omega$. The code has right idealizer $\F_q I_n$
by the choice of $V$ and invariance of the right idealizer under
field extension. Let $B_0$ be the bound for the geometric fibers
on the open subset in Proposition~\ref{prop:finite-tuple}. Then
\[
 \#\Phi(V(K))\geqslant \frac{\#V(K)}{B_0}
                  \geqslant \frac{q^{Md}}{2B_0}.
\]
For each distinct projective point in this image choose one
preimage in $V(K)$ and attach to it the code of that preimage.
This choice does not require the code class to be constant on a
fiber of $\Phi$. For any one class among the chosen codes, fix a
representative with evaluation vector $\bvec$. By
Proposition~\ref{prop:matrix-recovery}, the projective point of
every other chosen code in that class belongs to
\[
 \bigl\{[\bvec^{[j]}V']:\ 0\leqslant j<M,\
                        V'\in\GL_n(\F_q)\bigr\}.
\]
The scalar in \eqref{eq:tuple-equivalence} disappears in projective
space. The set has at most $M|\GL_n(\F_q)|$ elements regardless
of the stabilizer of $[\bvec]$. Consequently
\[
 \Nsc(M)\geqslant
 \frac{q^{Md}}{2B_0 M|\GL_n(\F_q)|}.
\]
Together with $\Nsc(M)\leqslant\Nall(M)$ and the upper bound this
proves part~(i).

\medskip
\emph{A closed subset containing the exceptional points.}
For part~(ii) we take $M$ sufficiently large that $M>n$.
On \emph{each} geometric component $Z$ of $X(\mathfrak j)$ choose
a nonempty open subset $U_Z$ as in Lemma~\ref{lem:avoid}. Since
the components are disjoint and open, their chosen subsets have
union $U$ open in $X(\mathfrak j)$ and dense in every component.
The Frobenius $\sigma$ permutes the components. Hence every
$\sigma^i(U)$ is again open and dense in each component.
The complement of $U$ is defined over a finite extension of $\kappa$,
since its defining equations on a finite affine cover involve only
finitely many elements of $\Omega$. Choose $v\geqslant1$ with
$\sigma^v(U)=U$. Then
\[
 U^\circ=\bigcap_{i=0}^{v-1}\sigma^i(U)
\]
is $\sigma$-stable and remains dense in every component by
irreducibility of the components. By finite Galois descent it is
the base change of an open subset $\mathcal U\subseteq\mathcal X$
over $\kappa$. Give the complement
$\mathcal E=\mathcal X\setminus\mathcal U$ its reduced closed
subscheme structure. It is fixed independently of $M$, and
$\dim\mathcal E\leqslant d-1=R-2$ because its base change contains
no geometric component of $\mathcal X$.

For any embedding $\kappa\hookrightarrow K$ consider a point
$y\in\mathcal U(K)$. Extend the embedding to identify $\Omega$
with an algebraic closure of $K$. Since $U^\circ\subseteq U$,
the span $W$ of the evaluation points at $y$ satisfies
$\Mult(W)=\F_q$ and has no $\F_q$-basis of the form
$(y_0\theta^i)_{i=0}^{n-1}$ with $y_0\ne0$.
These assertions hold in any coordinate by
Proposition~\ref{prop:coordinate-independence} and the invariance
under scaling used in Lemma~\ref{lem:avoid}.
Corollary~\ref{cor:mult-embedding} embeds the right idealizer into
$\Mult(W)$. Since the right idealizer contains $\F_q I_n$, it equals
$\F_q I_n$.

Suppose that the code at $y$ is equivalent to a code of
Proposition~\ref{prop:projective-idealizer} for some admissible $e$.
Both codes satisfy \eqref{eq:recover-line} with the same $H,L$.
Thus \eqref{eq:tuple-equivalence} gives
$W_{\mathrm{pr}}=\mu W^{[j]}$ for some $\mu\in K^\times$ and
$0\leqslant j<M$. For $\lambda\in K$, the inclusion
$\lambda W_{\mathrm{pr}}\subseteq W_{\mathrm{pr}}$ is equivalent,
after cancellation of $\mu$ and application of inverse Frobenius,
to $\lambda^{[-j]}W\subseteq W$. If $e>1$, it follows that
\[
 \F_{q^e}=\Mult(W_{\mathrm{pr}})
          =\Mult(W)^{[j]}=\F_q,
\]
a contradiction. If $e=1$, equation~\eqref{eq:projective-sum}
gives the basis $(\Delta^{-1}\theta^i)_{i=0}^{n-1}$ of
$W_{\mathrm{pr}}$ over $\F_q$. Multiplying by $\mu^{-1}$ and
applying $[-j]$ gives the basis
\[
 \bigl((\mu^{-1}\Delta^{-1})^{[-j]}
                (\theta^{[-j]})^i\bigr)_{i=0}^{n-1}
\]
of $W$, contrary to the choice of $U_Z$. The same open subset
therefore excludes all the admissible choices of $e$ simultaneously.

\medskip
\emph{From exceptional points to exceptional classes.}
Every point of $\mathcal U(K)$ gives a class counted by $\Ngood(M)$.
Consequently, if a class counted by $\Nall(M)$ is not counted by
$\Ngood(M)$, every point representing it lies in $\mathcal E(K)$
for the corresponding embedding. The converse is unnecessary,
since $\mathcal E$ may also contain points giving classes counted
by $\Ngood(M)$. For each embedding, points in a single Frobenius
orbit on $\mathcal E(K)$ give equivalent codes by the first part
of the proof. We therefore obtain the upper bound
\[
 0\leqslant \Nall(M)-\Ngood(M)
 \leqslant
 \sum_{\iota\in\operatorname{Hom}_{\F_q}(\kappa,K)}
 \#\bigl(\mathcal E(K;\iota)/\langle\sigma\rangle\bigr),
\]
where $\mathcal E(K;\iota)$ denotes the set of $K$-points of
$\mathcal E$ for the $\kappa$-algebra structure $\iota$ on $K$.

\Needspace{11\baselineskip}
When $R=2$, the scheme $\mathcal E$ has dimension at most zero.
Its number of geometric points is bounded independently of $M$.
For $R\geqslant3$ we apply Lemma~\ref{lem:orbit-estimate} with
$t=R-2\geqslant1$ to the same fixed scheme $\mathcal E$.
There are only $d_{\mathfrak c}$ embeddings, so we have proved
\begin{equation}\label{eq:exceptional-count}
 0\leqslant \Nall(M)-\Ngood(M)
 \leqslant
 \begin{cases}
 C_0,&R=2,\\
 C_0 q^{M(R-2)}/M,&R\geqslant3
 \end{cases}
\end{equation}
for a constant $C_0$ depending only on the fixed data.
By part~(i), $\Nall(M)\geqslant c_1 q^{M(R-1)}/M$ for all
sufficiently large multiples $M$ of $c_*$. In particular, $\Nall(M)$ is positive on this sequence.
Combining its lower bound with \eqref{eq:exceptional-count} yields
\[
 \begin{aligned}
 0\leqslant 1-\frac{\Ngood(M)}{\Nall(M)}
 &=\frac{\Nall(M)-\Ngood(M)}{\Nall(M)}\\
 &\leqslant\frac{C_0}{c_1}
 \begin{cases}
 \displaystyle\frac{M}{q^M},& R=2,\\[5pt]
 \displaystyle\frac{q^{M(R-2)}/M}{q^{M(R-1)}/M},& R\geqslant3 .
 \end{cases}
 \end{aligned}
\]
In the second case the factors $1/M$ cancel and the quotient is
$q^{-M}$. Both bounds tend to zero, proving part~(ii).
\end{proof}

\subsection{Open questions}

Can one bound the smallest possible value of $M_*$ in
Theorem~\ref{thm:generic}(iii) explicitly in terms of the prescribed
data? Theorem~\ref{thm:classes} gives
$\Ngood(M)\leqslant\Nsc(M)\leqslant\Nall(M)$ and
$\Ngood(M)/\Nall(M)\to1$ along multiples of $c_*$. By
\eqref{eq:class-count}, the largest difference between any two
of the three counts after multiplication by $M/q^{M(R-1)}$ is bounded by
$c_2(1-\Ngood(M)/\Nall(M))$, which tends to zero. Does $M\Nall(M)/q^{M(R-1)}$ have a
limit along these multiples, possibly after restriction to finer
congruence classes?

\section*{Disclosure on AI Use}
The authors used OpenAI's ChatGPT to assist with drafting and revision,
the formulation and exposition of mathematical results and proofs,
literature and citation checks, and the development and testing of the
accompanying Python verification code. The assistance also
included checking examples and developing the arguments on
Frobenius conjugates, comparison of the spans of evaluation points,
counting equivalence classes, and estimating the proportion of
exceptional classes. The authors assume responsibility for all content.

\Needspace{8\baselineskip}

\end{document}